\documentclass{aastex701}
\usepackage{amsmath,amssymb,mathtools,bm,booktabs,array}
\usepackage{subcaption}
\graphicspath{{figures/}}

\newcommand{\dd}{\mathrm{d}}
\newcommand{\RI}{R_{\mathrm{I}}}
\newcommand{\MI}{M_{\mathrm{I}}}
\newcommand{\Md}{M_{\mathrm{disk}}}
\newcommand{\rb}{r_{\mathrm{b}}}
\newcommand{\rin}{r_{\mathrm{in}}}
\newcommand{\tdamp}{t_{\mathrm{damp}}}
\newcommand{\tI}{t_I}
\newcommand{\tarr}{t_{\mathrm{arr}}}
\newcommand{\tvisc}{t_{\mathrm{visc}}}
\newcommand{\tcool}{t_{\mathrm{cool}}}
\newcommand{\Rc}{R_{\mathrm{dep}}}

\shorttitle{Debris Disk Evolution and the Iapetus Ridge}
\shortauthors{Niraj K. Inamdar}
\journalinfo{}

\makeatletter\def\affil@error#1{}\AtBeginDocument{\let\tabular\savetabular}\makeatother 
\begin{document}

\title{Coupled Formation and Evolution of Debris Disks Around an Oblate Moon: Viscous Fronts, Tilt Damping, and the Iapetus Ridge}

\author{Niraj K. Inamdar}
\email[show]{nki@alum.mit.edu}

\begin{abstract}
We model a debris ring that forms inclined around an oblate moon, spreads under its own viscosity, and has its tilt wound and damped by the nodal precession of the moon's $J_2$, and we apply it to the equatorial ridge of Iapetus. Surface density, particle velocity dispersion, and tilt are evolved together. The outcome is set by the ratio of the time the debris takes to reach the moon to the time the tilt takes to damp. The first debris to arrive comes from the spreading front, where the viscosity vanishes and the winding law of a uniform ring fails, so we solve the density and tilt together at the front and use a numerical solver for the full problem. Over ring masses of $10^{18}$--$2\times10^{20}$ kg the first few percent of the delivered mass switches from equatorial to inclined (by more than $1^\circ$) at $2.7\times10^{19}$ kg for $J_2=0.01$ and $7.1\times10^{18}$ kg for $10^{-3}$, which lies at the edge of the range where ring self-gravity dominates. A single value of the front parameter describes both, warp heating shifts the threshold by at most $\sim50\%$, and the particle-size rule shifts the simplified-model threshold by a factor of $3$ for $1$ km particles and by two orders of magnitude for $20$ m particles. A broad ring that supplies the ridge, $\sim(1$--$14)\times10^{18}$ kg, lies below the threshold at $J_2=0.01$, so its deposit is equatorial for initial tilts up to $\sim45^\circ$, without assuming an equatorial start. The narrower annulus of an impact ($1.5$--$1.87$ moon radii) has a threshold lower by a factor of $\sim3$. An impact ring supplying the ridge, $\sim(0.5$--$7)\times10^{18}$ kg, is equatorial for $J_2\sim0.01$ below $\sim5\times10^{18}$ kg at $i_0=20^\circ$ and $\sim4\times10^{18}$ kg at $45^\circ$, which covers the lower part of its range; at these masses its own precession is $0.4$--$0.65$ of that from $J_2$. Such a ring requires an impactor of $\sim75$--$500$ km at $5$ km/s, near or above the $\sim30$--$85$ km that the basins of Iapetus imply at that speed, so infall from a disrupted satellite or the sum of many impacts is more likely. Iapetus has a higher critical ring mass than the other mid-sized Saturnian moons, so an impact ring there is more likely to deposit equatorially. The bluish band on Rhea, whose $1.8^\circ$ tilt may reflect the mapping coordinates, fits an equatorial deposit from a ring lighter than $\sim7\times10^{18}$ kg ($\sim2\times10^{18}$ kg for an impact annulus).
\end{abstract}


\section{Introduction}\label{sec:intro}
Impacts and tidal disruption can place a large mass of debris in orbit around a planetary body. Such debris disks are thought to be the raw material of satellites, as proposed for Phobos and Deimos \citep{Hyodo17b}, and of ring-like deposits on the surface of the parent body, as proposed for the equatorial ridge of Iapetus \citep{Levison11}. A disk of this kind is a dense collection of colliding solids. Collisions transport angular momentum so that the disk spreads viscously, with the inner part accreting onto the body and the outer part moving outward \citep{LBP74,Pringle81}, and they dissipate the random motions of the particles, which are in turn heated by the shear of the orbital flow \citep{GT78,Daisaka01,Salo18}. The viscosity therefore depends on the particle velocity dispersion, which depends on the particle size and the surface density of the disk, so the spreading is nonlinear.

A second process modifies the orientation of the disk. An oblate body with quadrupole moment $J_2$ makes each orbit precess about its spin axis at a rate that depends on radius, so a disk that begins inclined to the equator is twisted into a warp. Collisions damp the warp, and the disk relaxes to the equatorial plane \citep{GT82,Pringle92,Ogilvie99}. The two processes compete when the disk deposits its mass on the body. If the debris reaches the surface before the tilt has damped, the deposit records the initial inclination of the disk. If it arrives later, the deposit lies on the equator. The question then is how this competition depends on the mass of the disk, on $J_2$ and on the particle size, since the mass sets the surface density, the viscosity, and the time to reach the body.

\begin{figure*}[t]
\centering\includegraphics[width=\textwidth]{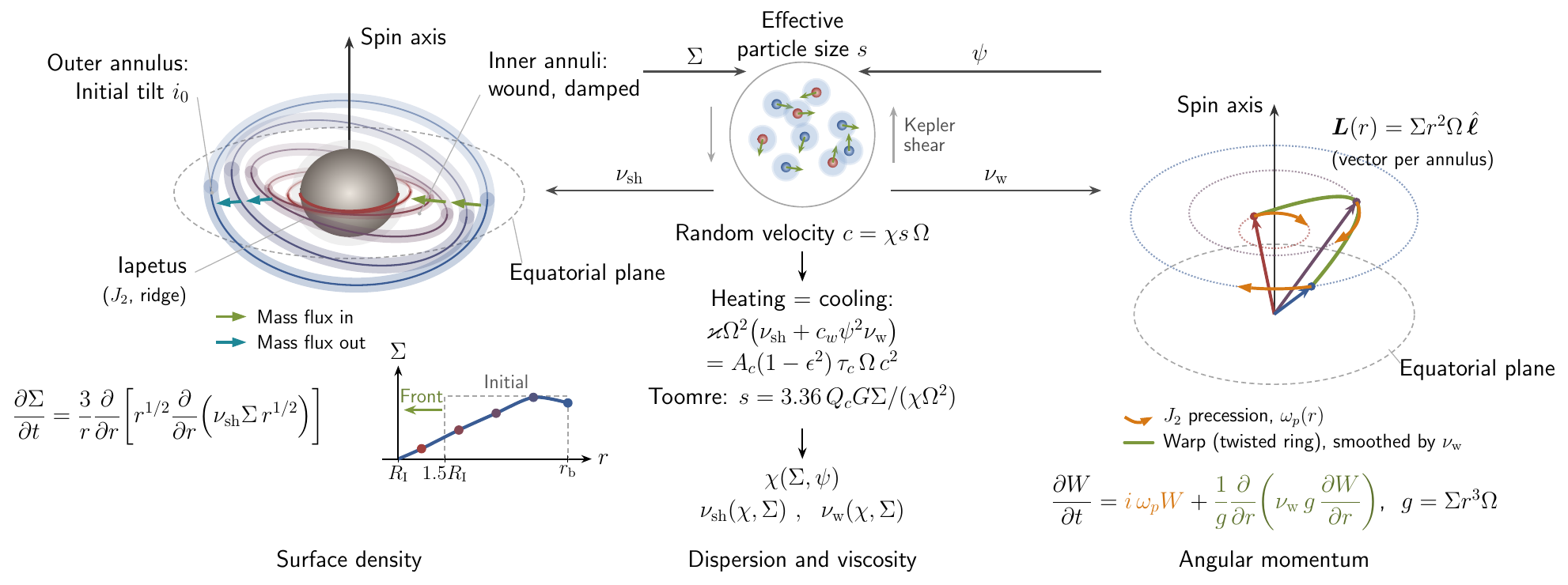}
\caption{Geometry and coupling of the model. \emph{Left:} A debris ring around an oblate moon. The outer annulus starts with the tilt $i_0$ of the impact debris, and the inner annuli have precessed to different node longitudes, so the tilt is wound and damped. The ring spreads from its initial annulus ($1.5\,\RI\le r\le r_{\mathrm{b}}$, with $r_{\mathrm{b}}$ the outer edge of the viscous zone; the dashed line in the surface-density inset is the initial profile), and the inner edge of the profile, the front, moves toward the surface (Sec.~\ref{sec:density}). Arrows show the viscous mass flux, inward (green) and outward (teal). \emph{Right:} The angular momenta of three annuli. The $J_2$ of the moon precesses each about the spin axis (orange arcs), which twists the ring (green curve), and the viscous warp torque, with diffusivity $\nu_{\mathrm{w}}$, smooths the twist (Sec.~\ref{sec:tilt}). \emph{Center:} The random velocity $c=\chi s\Omega$ ($s$ the particle radius, $\Omega$ the orbital frequency, $\chi$ a dimensionless factor) is set by heating from shear and warp dissipation against collisional cooling, with the particle size $s$ set by marginal gravitational stability (Secs.~\ref{sec:fast} and~\ref{sec:feedback}). The velocity dispersion fixes the shear viscosity $\nu_{\mathrm{sh}}$ and the warp diffusivity $\nu_{\mathrm{w}}$, which feed back to the surface density and the tilt.}\label{fig:geom}
\end{figure*}

Iapetus offers a test for these competing processes. Its equatorial ridge is the best-preserved candidate for a ring deposit, and a ridge that lies exactly on the equator constrains the ring that made it. Following the arrival of the first debris requires that we follow the surface density, the velocity dispersion, and the tilt together. We therefore develop a model of a debris ring around an oblate body that evolves all three, and we ask under what conditions it deposits an equatorial ridge. Figure~\ref{fig:geom} shows the geometry and the three coupled parts of the model.

\subsection{Iapetus and Its Equatorial Ridge}
Iapetus has a mass $\MI=1.806\times10^{21}$ kg, a mean radius of $734.3$ km, a mean density of $1090$ kg/m$^3$, and a synchronous orbit of semimajor axis $3.561\times10^6$ km around Saturn \citep{Thomas10,NSSDC}. Its Hill radius is $49\,\RI$ \citep{MD99,BT08}, far outside the region $r\lesssim2.8\,\RI$ in which a debris ring spreads (Sec.~\ref{sec:fast}).

The equatorial ridge follows the equator over $\sim110^\circ$ of longitude (about $1300$ km), reaches $\sim13$ km in height in topographic models and $\sim20$ km in limb profiles, and is $\sim20$--$70$ km wide \citep{Porco05,Giese08,LopezGarcia14}. It is incompletely imaged and heavily cratered, so its mass is uncertain: published values are $4.4\times10^{18}$ kg \citep{Ip06}, $3\times10^{18}$ kg \citep{CastilloRogez07}, and a lower limit of $5.5\times10^{17}$ kg \citep{Levison11}, and the quoted cross-sections give $3.4\times10^{17}$ kg for a rectangular $13\times20$ km section along $1300$ km. We take
\begin{equation}\label{eq:Mridge}
M_{\mathrm{ridge}}\sim(0.3\text{--}4)\times10^{18}\ \mathrm{kg},
\end{equation}
which is $2\times10^{-4}$ to $2\times10^{-3}$ of $\MI$. The flank slopes of $\sim30$--$40^\circ$ are near the angle of repose, as expected for debris that fell in \citep{LopezGarcia14}.

The ridge lies on the equator of a body whose shape is that of a rapid rotator: the oblateness matches hydrostatic equilibrium at a spin period of $\simeq16$ h, compared with the present $79$ d. This oblateness is a relic of an early fast spin, frozen in as the body despun \citep{Thomas10,CastilloRogez07}. The $J_2$ of Iapetus has not been measured by a spacecraft. A homogeneous ellipsoid with the observed semiaxes gives an upper limit $J_2=0.018$.  Central condensation lowers it, and we use $J_2=0.01$ as a baseline and vary it between $10^{-3}$ and $1.8\times10^{-2}$. The tide of Saturn takes over from $J_2$ at $r_{\mathrm{cross}}=3.7$, $5.9$, and $6.7\,\RI$ for $J_2=10^{-3}$, $0.01$, and $1.8\times10^{-2}$, all outside the outer boundary of the viscous zone, $\rb=2.82\,\RI$ (Eq.~\ref{eq:rb}), so the oblateness sets the precession inside the ring.

\citet{Levison11} proposed that the ridge is the remnant of a ring formed from a satellite created by a giant impact, with a ring spreading time of $9$--$286$ yrs (see also \citealt{Dombard12}). The relaxation of an inclined debris disk to the equator of an oblate body has been argued for the disk that formed Phobos and Deimos \citep{Hyodo17b}, and the collisional damping of inclinations has been modeled by \citet{Jankovic24}. Neither follows the spreading of the disk together with the transport of its tilt, which we do here. For a ring that begins inclined, \citet{Marzari20} shows that the $J_2$ of an oblate body disperses the ring into a torus on a short timescale. Ridges on the small moons of Saturn's rings (Pan, Atlas, Daphnis) have been modeled as the accretion of ring particles onto a moon \citep{Charnoz07,Quillen21}, with a ring that is already flat and equatorial, so the ring's inclination does not enter. For Iapetus, the initial inclination of the ring is an open question. Comparing a viscous diffusion time with a precession time to decide whether a disk stays warped has been done for protostellar disks \citep{Terquem13}, but without the mass leaving the disk. We ask whether an equatorial deposit follows from a ring that begins inclined, and for which ring masses.

The rest of the paper is organized as follows. In Section~\ref{sec:toy}, we develop a reduced analytic model of the spreading ring and define the ratio $\Rc$ that decides whether delivered material is equatorial. In Section~\ref{sec:detailed}, we add heating by the damping warp and a second population of particles. In Section~\ref{sec:numerics}, we describe the numerical solver, solve the density front analytically, and map the outcomes against ring mass. In Section~\ref{sec:ic}, we derive the initial ring from an impact debris cloud. In Section~\ref{sec:discussion}, we apply the model to the ridge and to other moons, map the outcomes in the plane of $J_2$ and ring mass, and state the assumptions. In Section~\ref{sec:conclusions}, we summarize our conclusions. Table~\ref{tab:notation} lists the symbols used in the paper.

\begin{table*}
\centering
\scriptsize
\renewcommand{\arraystretch}{0.92}
\caption{Symbols used in this paper. A few symbols are used for two quantities in different parts of the paper; each is marked and is clear from its context.\label{tab:notation}}
\begin{tabular}{llll}
\hline\hline
Symbol & Definition & Symbol & Definition\\
\hline
$\MI$, $\RI$ & \parbox[t]{0.34\textwidth}{\raggedright Mass and mean radius of Iapetus} & $\gamma_b$, $\ell_b$ & \parbox[t]{0.34\textwidth}{\raggedright Decay rate and width of the edge boundary layer; $\gamma$ is also a launch zenith angle in Sec.~\ref{sec:torus}}\\
$J_2$ & \parbox[t]{0.34\textwidth}{\raggedright Quadrupole (oblateness) coefficient of the body} & $i_{\mathrm{th}}$ & \parbox[t]{0.34\textwidth}{\raggedright Inclination threshold for the deposit ($1^\circ$)}\\
$r$, $\Omega$ & \parbox[t]{0.34\textwidth}{\raggedright Orbital radius; Keplerian frequency $\sqrt{G\MI/r^3}$} & $\Rc$ & \parbox[t]{0.34\textwidth}{\raggedright Ratio $\tarr/\tI$}\\
$\Md$ & \parbox[t]{0.34\textwidth}{\raggedright Ring mass} & $\nu_v$ & \parbox[t]{0.34\textwidth}{\raggedright Vertical shear viscosity, $2\nu_{\mathrm{w}}$}\\
$\rho$, $s$, $s_{\min}$ & \parbox[t]{0.34\textwidth}{\raggedright Particle density ($10^3$ kg/m$^3$), radius, and size floor ($1$ m)} & $H$ & \parbox[t]{0.34\textwidth}{\raggedright Layer thickness $c/\Omega$}\\
$c$, $\chi$ & \parbox[t]{0.34\textwidth}{\raggedright Random velocity; its ratio $c/(s\Omega)$ to the shear across a particle} & $\zeta$, $\zeta_n$ & \parbox[t]{0.34\textwidth}{\raggedright Azimuth and line of nodes}\\
$A_d$, $C_t$, $A_c$ & \parbox[t]{0.34\textwidth}{\raggedright Coefficients of the finite-size and translational viscosity and of the cooling ($1$, $0.23$, $8/(3\pi)$)} & $\psi$, $\psi_{\mathrm{eff}}$, $\psi_{\mathrm{c}}$ & \parbox[t]{0.34\textwidth}{\raggedright Warp $r|\partial_r\bm\ell|$; warp averaged over the layer; threshold for the hot state}\\
$\varkappa$ & \parbox[t]{0.34\textwidth}{\raggedright Heating efficiency, fixed by $\epsilon_c$} & $f_S$, $f_L$ & \parbox[t]{0.34\textwidth}{\raggedright Mass fractions of the small and large populations}\\
$\tau$, $\tau_c$, $F$ & \parbox[t]{0.34\textwidth}{\raggedright Optical depth; collisional optical depth $F\tau$; gravitational focusing factor} & $\sigma_S$, $\sigma_L$ & \parbox[t]{0.34\textwidth}{\raggedright One-dimensional velocity dispersions of the populations; $\sigma$ is also the viscosity coefficient in $\nu_{\mathrm{sh}}=\sigma\Sigma^2$ in Sec.~\ref{sec:front}}\\
$\nu_{\mathrm{sh}}$ & \parbox[t]{0.34\textwidth}{\raggedright Shear viscosity} & S, L & \parbox[t]{0.34\textwidth}{\raggedright Small and large populations}\\
$\epsilon$, $\epsilon_c$ & \parbox[t]{0.34\textwidth}{\raggedright Restitution coefficient ($0.5$); critical value ($0.65$); distinct from $\varepsilon$ below} & $\delta$ & \parbox[t]{0.34\textwidth}{\raggedright Extra cooling of L by S}\\
$Q_c$ & \parbox[t]{0.34\textwidth}{\raggedright Marginal Toomre parameter ($2$)} & $K_{\mathrm{sh}}$, $K_{\mathrm{w}}$ & \parbox[t]{0.34\textwidth}{\raggedright Ratios of the two-population viscosity and warp diffusivity to the one-population values}\\
$\rin$, $\rb$ & \parbox[t]{0.34\textwidth}{\raggedright Inner edge of the initial annulus ($1.5\,\RI$); outer edge of the viscous zone ($2.82\,\RI$)} & $\beta$ & \parbox[t]{0.34\textwidth}{\raggedright Weight of the population's own viscosity in its spreading}\\
$\tilde r_h$, $\tilde r_h^{\mathrm{c}}$ & \parbox[t]{0.34\textwidth}{\raggedright Dimensionless Hill radius of two touching particles; threshold for binding ($1.2$)} & $x_e$, $\Lambda$ & \parbox[t]{0.34\textwidth}{\raggedright Distance of the ring edge from the body, $\simeq0.5\,\RI$; diffusion length $(3\nu_{\mathrm{sh},0}t)^{1/2}$}\\
$\tcool$, $\tdamp$, $\tvisc$ & \parbox[t]{0.34\textwidth}{\raggedright Cooling, tilt-damping, and viscous times} & $\xi$, $f(\xi)$, $\xi_f$ & \parbox[t]{0.34\textwidth}{\raggedright Similarity coordinate; surface-density profile; position of the front; $f$ is also a mass fraction in Sec.~\ref{sec:twopop}}\\
$\mathcal L$, $\Delta$ & \parbox[t]{0.34\textwidth}{\raggedright Width of the viscous zone, $\rb-\RI$; gap to the body, $\rin-\RI$} & $\Pi$, $\Pi_{\mathrm{front}}$, $\Pi_c$ & \parbox[t]{0.34\textwidth}{\raggedright Front parameter; its value at arrival; critical value}\\
$\Sigma$, $\Sigma_0$ & \parbox[t]{0.34\textwidth}{\raggedright Surface density; its initial value} & $M_{1/2}$, $M_{\mathrm{crit}}$, $M_{\mathrm{SG}}$ & \parbox[t]{0.34\textwidth}{\raggedright Ring mass at which half of the delivery is inclined; ring mass at which $\Pi_{\mathrm{front}}=\Pi_c$ (Eq.~\ref{eq:Mcrit}); ring mass at which ring self-gravity matters (Eq.~\ref{eq:Msg})}\\
$m$ & \parbox[t]{0.34\textwidth}{\raggedright Fraction of the ring mass remaining in the viscous zone; also the impactor mass in Sec.~\ref{sec:ic}} & $\varepsilon$ & \parbox[t]{0.34\textwidth}{\raggedright Fraction of $v_{\mathrm{esc}}$ below which ejecta return; distinct from $\epsilon$ above}\\
$t_0$, $\tarr$, $\tI$ & \parbox[t]{0.34\textwidth}{\raggedright Depletion time; arrival time of the first mass; time for the edge tilt to fall below $i_{\mathrm{th}}$} & $\mu$ & \parbox[t]{0.34\textwidth}{\raggedright Ejecta velocity exponent ($0.55$)}\\
$f_{\mathrm{in}}$, $f_{\mathrm{dep}}$ & \parbox[t]{0.34\textwidth}{\raggedright Fraction of the mass leaving inward; delivered fraction} & $U$, $m$ & \parbox[t]{0.34\textwidth}{\raggedright Impact speed; impactor mass ($m$ is also the remaining mass fraction above)}\\
$\nu_2^{\mathrm{P}}$ & \parbox[t]{0.34\textwidth}{\raggedright Warp viscosity of \citet{PP83} and \citet{Pringle92}} & $C_m$ & \parbox[t]{0.34\textwidth}{\raggedright Coefficient of the ejecta mass law ($0.14$)}\\
$\varrho$ & \parbox[t]{0.34\textwidth}{\raggedright Ratio $\nu_{\mathrm{w}}/\nu_{\mathrm{sh}}$} & $n$ & \parbox[t]{0.34\textwidth}{\raggedright Orbital mean motion of Iapetus about Saturn; also the exponent of $\nu_{\mathrm{sh}}\propto\Sigma^n$ in Eq.~(\ref{eq:nun})}\\
$\omega_p$, $\omega_p'$ & \parbox[t]{0.34\textwidth}{\raggedright Nodal precession rate; its radial gradient} & $v_{\mathrm{esc}}$, $v_{\mathrm{low}}$, $v_{\mathrm{high}}$ & \parbox[t]{0.34\textwidth}{\raggedright Escape speed; lower and upper speeds bounding the ejecta that stay bound}\\
$k$ & \parbox[t]{0.34\textwidth}{\raggedright Radial wavenumber of the winding tilt, $\omega_p't$} & $\eta$ & \parbox[t]{0.34\textwidth}{\raggedright Fraction of the impact energy in the bound ejecta ($0.1$)}\\
$W$, $\bm\ell$, $i_0$ & \parbox[t]{0.34\textwidth}{\raggedright Complex tilt $\ell_x+i\ell_y$; unit normal of the ring plane; initial tilt} & $M_{\mathrm{surv}}$, $w$, $f_{\mathrm{up}}$ & \parbox[t]{0.34\textwidth}{\raggedright Bound ejecta mass; speed-window factor; fraction of the cone above the horizon}\\
$g$ & \parbox[t]{0.34\textwidth}{\raggedright Weight $\Sigma r^3\Omega$ of the tilt equation} & $\varphi$, $\theta$ & \parbox[t]{0.34\textwidth}{\raggedright Half-angle and axis angle of the ejecta cone}\\
$c_w$, $f_w$ & \parbox[t]{0.34\textwidth}{\raggedright Weight of the warp heating ($4/9$); coefficient of the warp diffusivity ($1$)} & $a_c$ & \parbox[t]{0.34\textwidth}{\raggedright Radius of the circular orbit with the launch angular momentum}\\
$\nu_{\mathrm{w}}$ & \parbox[t]{0.34\textwidth}{\raggedright Warp diffusivity, $\tfrac12\nu_2^{\mathrm{P}}$} & $Z_{\mathrm{f}}$ & \parbox[t]{0.34\textwidth}{\raggedright Vertical half-thickness of the initial fan}\\
$\alpha$ & \parbox[t]{0.34\textwidth}{\raggedright Viscosity parameter $\nu_{\mathrm{sh}}/(cH)$} & $\lambda_1$ & \parbox[t]{0.34\textwidth}{\raggedright Slowest eigenvalue of the scaled tilt problem}\\
$\mathcal B$, $W_0$ & \parbox[t]{0.34\textwidth}{\raggedright Amplitude of the winding tilt; its initial value} & $Y$ & \parbox[t]{0.34\textwidth}{\raggedright Constant of the dispersion balance, $A_d(1-\epsilon_c^2)/C_t$}\\
$\tilde t$, $\tilde W$, $\tilde x$ & \parbox[t]{0.34\textwidth}{\raggedright Scaled time, tilt, and distance of Eq.~(\ref{eq:scaled})} & $u$ & \parbox[t]{0.34\textwidth}{\raggedright Logarithmic time $\ln t$ in the front solution}\\
$r_H$, $r_{\mathrm{cross}}$ & \parbox[t]{0.34\textwidth}{\raggedright Hill radius of Iapetus about Saturn; radius where the tide of Saturn equals the $J_2$ precession} & $\omega_{\mathrm{SG}}$, $\omega_{J_2}$ & \parbox[t]{0.34\textwidth}{\raggedright Precession rates from ring self-gravity and from $J_2$}\\
$t_{\mathrm{front}}$ & \parbox[t]{0.34\textwidth}{\raggedright Arrival time of the similarity front (Eq.~\ref{eq:tfront})} & $i_{\mathrm{dep}}$ & \parbox[t]{0.34\textwidth}{\raggedright Inclination of the arriving debris (Eq.~\ref{eq:idep})}\\
$t_{\mathrm{coll}}$, $t_{\mathrm{flat}}$ & \parbox[t]{0.34\textwidth}{\raggedright Collision time and flattening time of the initial fan} & $\rho_c$, $v_{\mathrm{rel}}$ & \parbox[t]{0.34\textwidth}{\raggedright Density and relative speed of the debris cloud}\\
$f_{\mathrm{inc}}$ & \parbox[t]{0.34\textwidth}{\raggedright Fraction of the delivered mass with tilt above $i_{\mathrm{th}}$} & $p(r)$ & \parbox[t]{0.34\textwidth}{\raggedright Fraction of the mass starting at $r$ that leaves inward}\\
$\mathcal D_w$ & \parbox[t]{0.34\textwidth}{\raggedright Warp dissipation per unit area} & $T$, $m_{\mathrm{c}}$ & \parbox[t]{0.34\textwidth}{\raggedright Tilt moment $m_{\mathrm{c}}W$, carried with the mass; mass of a grid cell}\\
$M_{\mathrm{ridge}}$ & \parbox[t]{0.34\textwidth}{\raggedright Mass of the ridge} & $M_{\mathrm{R}}$ & \parbox[t]{0.34\textwidth}{\raggedright Ring mass at which $\Rc=1$ (Eq.~\ref{eq:Mc})}\\
$M_{\mathrm{moon}}$ & \parbox[t]{0.34\textwidth}{\raggedright Mass of the moon} & $\hat v$ & \parbox[t]{0.34\textwidth}{\raggedright Launch speed in units of $v_{\mathrm{esc}}$}\\
$h$, $v$ & \parbox[t]{0.34\textwidth}{\raggedright Specific angular momentum and speed of a launched particle} & $P$ & \parbox[t]{0.34\textwidth}{\raggedright Warp-heating parameter $c_wf_w\psi_{\mathrm{eff}}^2$}\\
$q$ & \parbox[t]{0.34\textwidth}{\raggedright Mass ratio of the satellite of \citet{Levison11} to Iapetus} & $c^\star$, $D$ & \parbox[t]{0.34\textwidth}{\raggedright Parameter of the disruption threshold \citep{LS12}; impactor diameter}\\
\noalign{\vskip 5pt}
\hline
\end{tabular}
\end{table*}

\section{Simplified Model for Coupled Surface Density, Dispersion, and Angular Momentum Evolution}\label{sec:toy}

\subsection{Physical System and Assumptions}\label{sec:system}
A thin ring of equal spheres of density $\rho$ and radius $s$ orbits a body of mass $\MI$ and radius $\RI$, with surface density $\Sigma(r,t)$, circular frequency $\Omega=\sqrt{G\MI/r^3}$, and optical depth $\tau=3\Sigma/(4\rho s)$. The spheres are smooth and collide with a constant restitution coefficient, which we choose $\epsilon=0.5$. This is below the critical value $\epsilon_c=0.65$ of \citet{GT78}, so that collisions dissipate enough energy to balance viscous heating at every optical depth (Eq.~\ref{eq:chi}). The ring occupies the viscous zone $\RI\le r\le\rb$; both boundaries are absorbing: material that reaches the inner one accretes onto the body, and we assume that particles beyond the outer one, $\rb$, bind to one another and leave the ring (Sec.~\ref{sec:fast}). At $t=0$ the ring is a uniform annulus of mass $\Md$ between $\rin=1.5\,\RI$ and $\rb$, whose plane makes an angle $i_0$ with the equator, an initial inclination that we assume momentarily to be $20^\circ$ but vary in Sec.~\ref{sec:phase}. We assume that the ring is axisymmetric and thin with particles on circular orbits; that only the gravity and $J_2$ of the body act on it; that the particles have a single size; that the tilt obeys a linear equation; and that the thick torus left by an impact is replaced by a thin initial ring (Sec.~\ref{sec:ic}). We adopt $\RI=7.36\times10^5$ m, $\rho=1000$ kg/m$^3$, $J_2=0.01$, and $\Md=10^{18}$ kg unless stated otherwise.

\subsection{Velocity Dispersion and Particle Size}\label{sec:fast}
The random velocity $c$ is heated by the dissipation of the Keplerian shear and cooled by inelastic collisions \citep{GT78,GT82}:
\begin{equation}\label{eq:thermal}
\frac{\partial c^2}{\partial t}=\varkappa\,\Omega^2\,\nu_{\mathrm{sh}}-A_c(1-\epsilon^2)\,\tau_c\,\Omega\,c^2 ,
\end{equation}
where $\varkappa$ is an order-unity heating efficiency, $A_c=8/(3\pi)$, and the collision optical depth $\tau_c=F\tau$ includes the gravitational focusing factor \citep{Safronov69}
\begin{equation}\label{eq:F}
F=1+\frac{2\pi}{3}\frac{G\rho}{\chi^2\Omega^2},\qquad\chi\equiv\frac{c}{s\Omega},
\end{equation}
which does not depend on $s$. The viscosity has a translational part, from particles carrying angular momentum across a mean free path \citep{GT78}, and a finite-size part, from momentum handed across a particle diameter in contact \citep{AT86,WT88,Araki91}. Self-gravity wakes add a gravitational torque that we omit \citep{Daisaka01,Sega24}. Summing the first two,
\begin{equation}\label{eq:nu}
\nu_{\mathrm{sh}}=A_d\,s^2\Omega\,\tau_c+C_t\,\frac{c^2}{\Omega}\,\frac{\tau_c}{1+\tau_c^2},
\end{equation}
with $A_d=1$ for the contact term of \citet{AT86} and $C_t=0.23$, the coefficient of the translational term of \citet{GT78} in the form of \citet{Salmon10}, where $c$ is the radial velocity dispersion. The cooling time $\tcool=[A_c(1-\epsilon^2)\tau_c\Omega]^{-1}$ is hours, against the years over which $\Sigma$ and the tilt change, so we set $\partial c^2/\partial t=0$. For the baseline ring, $\tcool/\tdamp=4\times10^{-4}$, $8\times10^{-4}$, and $1.6\times10^{-3}$ at $r=1$, $1.5$, and $2.5\,\RI$, where $\tdamp$ is the tilt damping time of Sec.~\ref{sec:tilt} (Table~\ref{tab:timescales}). Equating the heating and cooling terms of Eq.~(\ref{eq:thermal}) and eliminating $\nu_{\mathrm{sh}}$ with Eq.~(\ref{eq:nu}) gives
\begin{equation}\label{eq:chi}
\begin{gathered}
\chi^2=\frac{Y}{(1-\epsilon^2)-(1-\epsilon_c^2)/(1+\tau_c^2)},\\[4pt]
Y=\frac{A_d(1-\epsilon_c^2)}{C_t},
\end{gathered}
\end{equation}
with $\epsilon_c^2\equiv1-\varkappa C_t/A_c$ and $\epsilon_c=0.65$ \citep{GT78}, so that $Y=2.51$ and $\chi=3.8$ in the thin limit. Because $F$ depends on $\chi$, Eqs.~(\ref{eq:F}) and~(\ref{eq:chi}) are solved by iteration.

Equation~(\ref{eq:chi}) gives $c$ for a given size. The particle size, on the other hand, requires different specification. We assume the ring holds the largest mass that it can without disintegrating, which is marginal stability to its own gravity, $Q=c\Omega/(3.36\,G\Sigma)=Q_c=2$ \citep{Toomre64,Daisaka01,Salmon10}, with a floor $s_{\min}=1$ m, so that $s$ is an effective particle size. We call this the Toomre or ``marginal-$Q$'' rule:
\begin{equation}\label{eq:sQ}
s=\max\!\left(\frac{3.36\,Q_c\,G\,\Sigma}{\chi\,\Omega^2},\,s_{\min}\right).
\end{equation}
(A two-population test in Sec.~\ref{sec:twopop} changes the viscosities by $\lesssim20\%$.) This is the state toward which a self-gravitating ring that can accrete and fragment would evolve. We adopt it as the baseline, and compare it with particles of fixed size, whose size does not adjust to $\Sigma$ (Sec.~\ref{sec:closures}). Particles bind to one another where $\tilde r_h$, the Hill radius of two touching particles divided by their separation $2s$, exceeds a threshold $\tilde r_h^{\mathrm{c}}$. For equal spheres $\tilde r_h=(\pi\rho/9\MI)^{1/3}r$, so the outer boundary is
\begin{equation}\label{eq:rb}
\rb=\tilde r_h^{\mathrm{c}}\left(\frac{9\MI}{\pi\rho}\right)^{1/3}=2.82\,\RI,\ \ \tilde r_h^{\mathrm{c}}=1.2,
\end{equation}
just outside the Roche limit of $2.5\,\RI$ \citep{Levison11,BT08}. The value $\tilde r_h^{\mathrm{c}}=1.2$ lies between the onset of aggregation in simulations of Saturn's rings ($\tilde r_h\simeq1.07$, \citealt{Michikoshi15}) and the sticking criterion of \citet{CE95} ($\tilde r_h\ge1.45$).

With Eq.~(\ref{eq:sQ}) the optical depth is independent of $\Sigma$, and
\begin{equation}\label{eq:nuQ}
\nu_{\mathrm{sh}}=B\,\frac{G^2\Sigma^2}{\Omega^3},\quad B=\frac{3.36\,\pi\,Q_cF}{12\chi \tilde r_h^3}\left(A_d+\frac{C_t\chi^2}{1+\tau_c^2}\right),
\end{equation}
which has the scaling of the self-gravity-wake viscosity measured in $N$-body simulations \citep{Daisaka01,Salo18}. For particles of fixed size, on the other hand, $\tau\propto\Sigma$ and $\nu_{\mathrm{sh}}\propto\Sigma$. We write both as a power law in $\Sigma$ \citep{Daisaka01,Salo18},
\begin{equation}\label{eq:nun}
\nu_{\mathrm{sh}}=\nu_{\mathrm{sh},0}\left(\frac{\Sigma}{\Sigma_0}\right)^n,\qquad n=2\ \text{(marginal $Q$)},\quad n=1\ \text{(fixed size)},
\end{equation}
where $\Sigma_0$ is the initial surface density of the annulus.

\begin{table}[!t]
\centering
\caption{Particle size and timescales at $\Sigma_0=1.0\times10^5$ kg/m$^2$ ($\Md=10^{18}$ kg, $\epsilon=0.5$, $J_2=0.01$, $i_0=20^\circ$, marginal-$Q$ size). The viscous time is $\tvisc=\mathcal L^2/(3\pi^2\nu_{\mathrm{sh}})$ with $\mathcal L=\rb-\RI$.}\label{tab:timescales}
\begin{tabular}{@{}rrrrrrrr@{}}
\toprule
$r/\RI$ & $s$ [m] & $\tau_c$ & $\nu_{\mathrm{sh}}$ [m$^2$/s] & $\nu_{\mathrm{w}}$ [m$^2$/s] & $\tcool$ [h] & $\tdamp$ [yrs] & $\tvisc$ [yrs]\\
\midrule
1.0 & 69 & 1.2 & 4.7 & 9.5 & 0.65 & 0.20 & 410\\
1.5 & 177 & 0.52 & 12 & 37 & 2.8 & 0.42 & 156\\
2.5 & 659 & 0.18 & 43 & 151 & 17 & 1.2 & 45\\
\bottomrule
\end{tabular}
\end{table}

\subsection{Surface Density}\label{sec:density}
The surface density obeys the thin-ring spreading equation \citep{LBP74,Pringle81,Armitage11},
\begin{equation}\label{eq:spread}
\frac{\partial\Sigma}{\partial t}=\frac{3}{r}\frac{\partial}{\partial r}\left[r^{1/2}\frac{\partial}{\partial r}\left(\nu_{\mathrm{sh}}\Sigma\,r^{1/2}\right)\right],
\end{equation}
with $\nu_{\mathrm{sh}}\Sigma r^{1/2}\to0$ at $\RI$ and $\rb$. The mass delivered to the body is the flux at $\RI$, and the mass lost is the flux at $\rb$. Treating the zone of width $\mathcal L=\rb-\RI=1.82\,\RI$ as a planar strip, with $x=r-\RI$, Eq.~(\ref{eq:spread}) becomes $\partial_t\Sigma=3\,\partial_x^2(\nu_{\mathrm{sh}}\Sigma)$. We write $\Sigma=\Sigma_0\,m(t)X(x)$ with the fundamental mode $X=\sin(\pi x/\mathcal L)$, which vanishes at both edges, and with $\nu_{\mathrm{sh}}\Sigma=\nu_{\mathrm{sh},0}\Sigma_0\,m^{n+1}X^{n+1}$ from Eq.~(\ref{eq:nun}). For $n=0$ the mode decays at the rate $3\nu_{\mathrm{sh}}(\pi/\mathcal L)^2$, and we use this rate for all $n$, replacing $\partial_x^2X^{n+1}$ by $-(\pi/\mathcal L)^2X$. The fraction $m=M/\Md$ remaining then obeys the depletion law
\begin{equation}\label{eq:drain}
\frac{\dd m}{\dd t}=-\frac{m^{n+1}}{t_0},\qquad t_0=\frac{\mathcal L^2}{3\pi^2\nu_{\mathrm{sh},0}},\qquad m(t)=\left(1+\frac{n\,t}{t_0}\right)^{-1/n},
\end{equation}
where $\nu_{\mathrm{sh},0}$ is evaluated at $\Sigma_0$ and $r=1.5\,\RI$. For $\Md=10^{18}$ kg, $\nu_{\mathrm{sh},0}=12$ m$^2$/s and $t_0=156$ yrs, within the $9$--$286$ yrs of \citet{Levison11}, whose ring surface density, the ridge mass spread over the region inside the Roche limit, is $(0.56$--$4.6)\times10^5$ kg/m$^2$, of the same order as our $\Sigma_0=1.0\times10^5$ kg/m$^2$. Since $t_0\propto\Md^{-n}$, $t_0=1.6$ yrs at $10^{19}$ kg. Material reaches the body after the front crosses the gap $\Delta=\rin-\RI=0.5\,\RI$:
\begin{equation}\label{eq:tarr}
\tarr=\frac{\Delta^2}{3\nu_{\mathrm{sh},0}}=0.75\,t_0=116\ \mathrm{yrs}.
\end{equation}
The fraction of the lost mass that goes inward follows from the requirement that $\Sigma$ vanish at both edges. Mass and angular momentum change only through the edges, where $\Sigma$ vanishes. Material leaving at $\RI$ carries the specific angular momentum $\sqrt{G\MI\RI}$ and at $\rb$ carries $\sqrt{G\MI\rb}$. Integrating over all time, the fraction of mass starting at $r$ that leaves inward is
\begin{equation}\label{eq:pabs}
p(r)=\frac{\sqrt{\rb}-\sqrt r}{\sqrt{\rb}-\sqrt{\RI}},
\end{equation}
independent of $\nu_{\mathrm{sh}}(r)$ (exact for $\nu_{\mathrm{sh}}=\nu_{\mathrm{sh}}(r)$, and tested for $\Sigma$-dependent $\nu_{\mathrm{sh}}$ below). Averaged over the annulus with weight $r\,\dd r$ it gives $f_{\mathrm{in}}=0.283$ for $\rin=1.5\,\RI$, and the delivered fraction is $f_{\mathrm{dep}}=f_{\mathrm{in}}(1-m)$ for $t\ge\tarr$.

\begin{figure*}[htbp]
\centering
\begin{subfigure}[t]{0.32\textwidth}\centering\includegraphics[width=\textwidth]{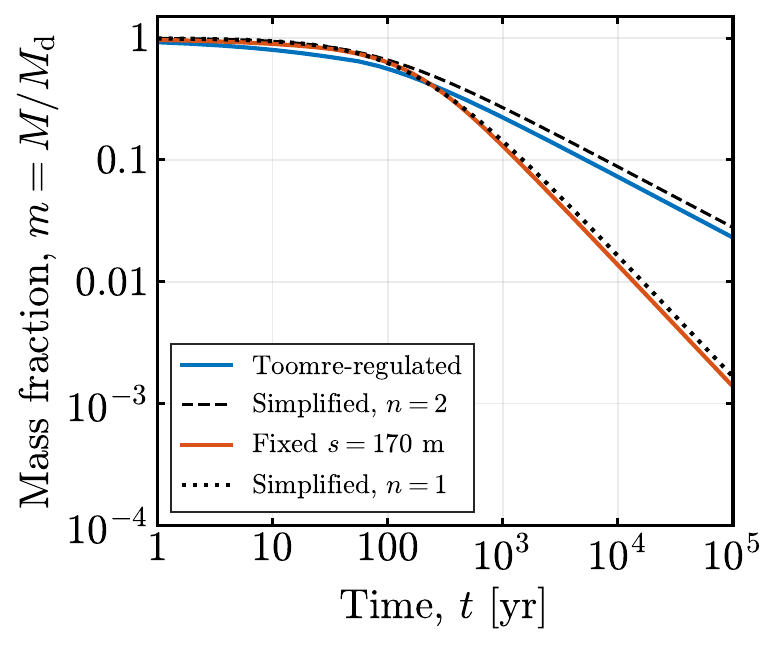}\caption{Mass remaining.}\end{subfigure}\hfill
\begin{subfigure}[t]{0.32\textwidth}\centering\includegraphics[width=\textwidth]{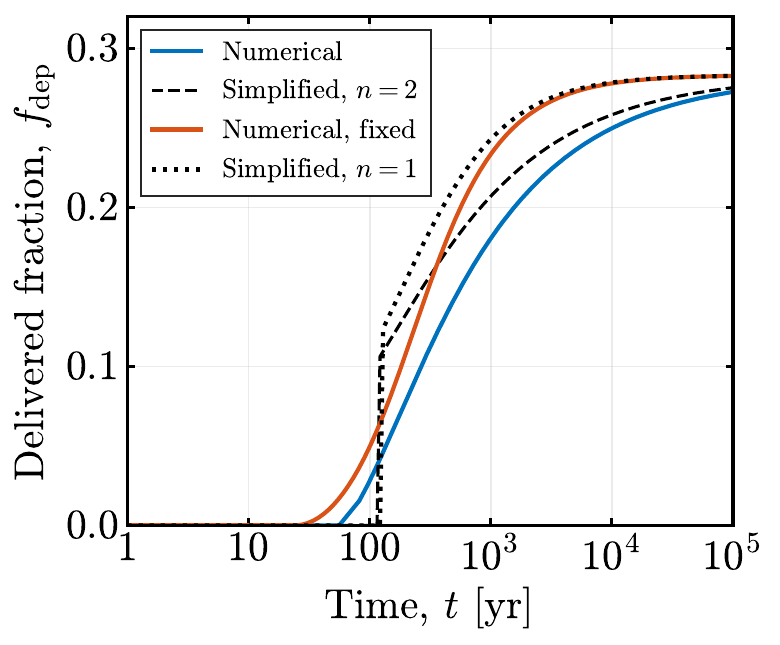}\caption{Mass delivered.}\end{subfigure}\hfill
\begin{subfigure}[t]{0.32\textwidth}\centering\includegraphics[width=\textwidth]{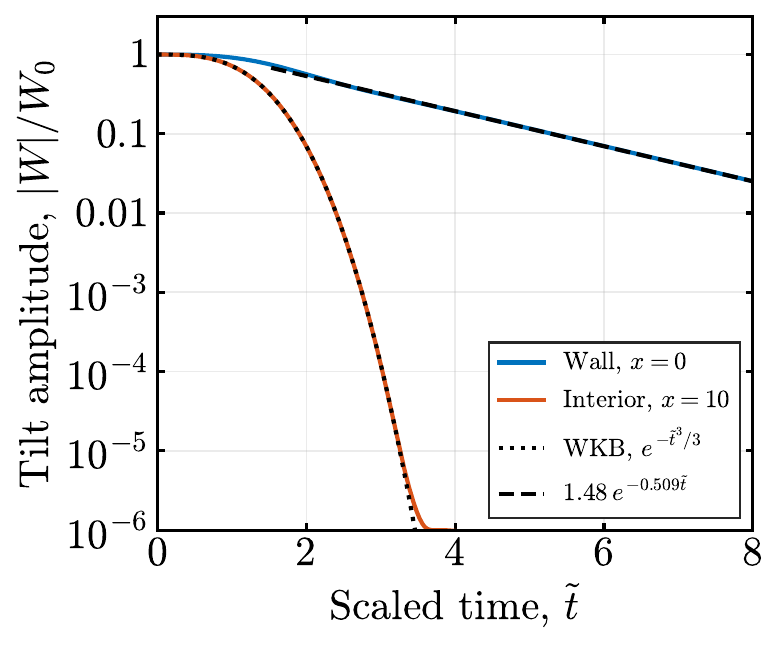}\caption{Tilt at a ring edge.}\end{subfigure}
\caption{The depletion law and the edge tilt for $\Md=10^{18}$ kg. (a) Fraction remaining in the viscous zone: numerical solution of Eq.~(\ref{eq:spread}) (solid) and the estimate of Eq.~(\ref{eq:drain}) (black), for the marginal-$Q$ ring ($n=2$) and for fixed size $170$ m ($n=1$). (b) Fraction delivered, with $f_{\mathrm{dep}}=f_{\mathrm{in}}(1-m)$. (c) Amplitude of the scaled tilt problem, Eq.~(\ref{eq:scaled}), at the edge and in the interior, against the winding law $e^{-\tilde t^3/3}$ and the edge law $1.48\,e^{-0.509\tilde t}$.}\label{fig:drain}
\end{figure*}

Figure~\ref{fig:drain}a,b compares these estimates with a numerical solution of Eq.~(\ref{eq:spread}). The remaining mass is $15$--$18\%$ below the estimate for the marginal-$Q$ ring, and within $5\%$ for fixed size at $t\le300$ yrs. The delivered fraction approaches $0.27$ and $0.28$, against $f_{\mathrm{in}}=0.283$. The delivery time is less well represented: the estimate is early by a factor of $2$--$2.6$ at intermediate times, because the mass near the outer edge leaves first, and late for the first $1\%$, because the front has an exponential tail. We therefore consider $\tarr$ to be accurate within a factor of $\sim 2-3$.

\subsection{Tilt of the Ring Plane}\label{sec:tilt}
The tilt of the ring plane relative to the equator is the complex amplitude $W=\ell_x+i\ell_y$ of the unit normal \citep{Hatchett81,PP83}, with $|W|=1$ initially. At leading order it obeys \citep{PP83,Ogilvie99,LP10}
\begin{equation}\label{eq:tilt}
\frac{\partial W}{\partial t}=\frac{1}{g}\frac{\partial}{\partial r}\left(\nu_{\mathrm{w}}\,g\,\frac{\partial W}{\partial r}\right)+i\omega_p(r)\,W,
\end{equation}
with $g=\Sigma r^3\Omega$, the nodal precession rate $\omega_p=-\tfrac32J_2\Omega(\RI/r)^2\cos i_0$ \citep{MD99}, and zero torque ($\partial_rW=0$) at both edges. Our warp diffusivity is half the warp viscosity of \citet{PP83} and \citet{Pringle92}, $\nu_{\mathrm{w}}=\tfrac12\nu_2^{\mathrm{P}}$, and we take it to have the structure of $\nu_{\mathrm{sh}}$, with a dimensionless coefficient $f_w$:
\begin{equation}\label{eq:nu2}
\nu_{\mathrm{w}}=f_w\,s^2\Omega\,\tau_c\left(A_d+\frac{\chi^2}{1+\tau_c^2}\right).
\end{equation}
The ratio $\varrho=\nu_{\mathrm{w}}/\nu_{\mathrm{sh}}$ is independent of $\Sigma$ and runs from $2.0$ to $3.5$ across the ring for $f_w=1$. We take $f_w=1$, which sets the coefficient of the contact term to $1$ where $\nu_{\mathrm{sh}}$ has $C_t=0.23$ (Eq.~\ref{eq:nu}). A kinetic estimate supports this value. If the tilt is carried by each particle and relaxed by collisions at the rate that sets $\nu_{\mathrm{sh}}$, then $\nu_{\mathrm{w}}$ is the diffusivity of a particle property under the epicyclic random walk. Its contact term equals that of $\nu_{\mathrm{sh}}$, and its translational term, with the collision rate fixed by the $C_t$ term of Eq.~(\ref{eq:nu}) and the velocity dispersions set by energy balance, gives $\varrho=1.8$ against $2.3$ at $\tau_c=1$, $1.5$ against $1.3$ at $\tau_c=3$, and larger values at low optical depth ($6.4$ against $3.4$ at $\tau_c=0.3$). The value $f_w=1$ is therefore representative to within $\sim25\%$ for $\tau_c\ge0.5$, which covers the gap that the front crosses ($\tau_c=1.2$ at $\RI$ and $0.52$ at $1.5\,\RI$) and sets the tilt of the first mass to arrive. At lower optical depth the estimate exceeds the model, by nearly a factor of $3$ at $\tau_c=0.18$ ($2.5\,\RI$). The fluid-disk analogue, $\varrho=1/(4\alpha^2)$ \citep{PP83}, gives values comparable to ours at $\RI$ ($1.9$) and larger outward ($11$ at $1.5\,\RI$ and $\sim100$ at $2.5\,\RI$ for the $\alpha$ below). A larger $\varrho$ damps the tilt faster, which makes the equatorial result more robust and raises the upper bound on the ring mass (Sec.~\ref{sec:ridge}). The results depend on $\varrho$ through the tilt at the front (Sec.~\ref{sec:front}), where the tip tilt changes by a factor of $2$--$3$ over $\varrho=2$--$4$. Varying $\epsilon$ from $0.2$ to $0.5$ changes $\nu_{\mathrm{sh}}$ and $\nu_{\mathrm{w}}$ by under $30\%$.

Equation~(\ref{eq:tilt}) is the linear limit of the twist equation of \citet{PP83}, valid when the viscosity parameter $\alpha=\nu_{\mathrm{sh}}/(cH)$ exceeds the opening angle $H/r$ of the disk, with $H=c/\Omega$. For the baseline ring $\alpha=0.36$, $0.15$, and $0.05$ and $H/r=2\times10^{-4}$, $5\times10^{-4}$, and $1\times10^{-3}$ at $r=1$, $1.5$, and $2.5\,\RI$, so the condition holds. The full equation has three further terms that we neglect: one that keeps $|\boldsymbol\ell|=1$, an advection of the tilt, and a radial inflow of mass. All scale with the warp $\psi=r|\partial_r\boldsymbol\ell|$. The warp at the front, which carries the tilt that reaches the body, is computed in Sec.~\ref{sec:front}. The warp-driven inflow of \citet{Pringle92} is quadratic in the warp, and including it requires the nonlinear twist equation coupled to $\Sigma$, which we do not solve. The heating that accompanies the warp is included in Sec.~\ref{sec:feedback}.

Differential precession winds the phase of $W$, so that $W=\mathcal B\,e^{i\omega_p(r)t}$ and the wavenumber grows as $k=\omega_p't$, with $\omega_p'=\tfrac72|\omega_p|/r$. Diffusion damps the wave at the rate $\nu_{\mathrm{w}}k^2$, giving
\begin{equation}\label{eq:wkb}
\frac{|W|}{W_0}=\exp\!\left(-\omega_p'^2\!\int_0^t\!\nu_{\mathrm{w}}\,t'^2\,\dd t'\right)=\exp\!\left(-\frac{\nu_{\mathrm{w}}\omega_p'^2t^3}{3}\right),
\end{equation}
with damping time $\tdamp=(3/\nu_{\mathrm{w}}\omega_p'^2)^{1/3}$. A decay of this cubic-exponential form was given for gas disks settling into the equatorial plane of an oblate galaxy by \citet{SCD88}, and used for viscous inclined disks by \citet{CS95}. This is exact for uniform $\nu_{\mathrm{w}}$ and $g$ and holds only in the uniform interior and fails at the spreading front, where $\nu_{\mathrm{w}}\to0$ (Sec.~\ref{sec:front}). For the baseline ring, $\tdamp$ rises from $0.20$ yrs at $r=\RI$ to $1.2$ yrs at $r=2.5\,\RI$ (Table~\ref{tab:timescales}).

The warp torque is proportional to $\partial_rW$ \citep{PP83}, so a free edge, which can carry no torque, requires $\partial_rW=0$. The winding solution, with the amplitude of Eq.~(\ref{eq:wkb}), has $\partial_rW=i\omega_p'tW\ne0$ for $t>0$ and cannot satisfy this, so a boundary layer of width $\ell_b=(\nu_{\mathrm{w}}/\omega_p')^{1/3}$ forms. In the scaled variables $\tilde x=(r-\RI)/\ell_b$ and $\tilde t=(\nu_{\mathrm{w}}\omega_p'^2)^{1/3}t$ the problem is parameter-free,
\begin{equation}\label{eq:scaled}
\partial_{\tilde t}\tilde W=\partial_{\tilde x}^2\tilde W+i\,\tilde x\,\tilde W,\qquad\partial_{\tilde x}\tilde W(0)=0,\qquad \tilde W(\tilde x,0)=1 ,
\end{equation}
and is solved by Airy functions \citep{AS64}. The slowest mode has $\lambda_1=-0.509+0.882\,i$ and wall amplitude $1.48$, so
\begin{equation}\label{eq:edge}
\frac{|W(\RI,t)|}{W_0}\to1.48\,e^{-\gamma_bt},\qquad\gamma_b=0.509\,(\nu_{\mathrm{w}}\omega_p'^2)^{1/3}=\frac{0.734}{\tdamp}.
\end{equation}
The edge tilt decays exponentially, with an $e$-folding time of $1.4\,\tdamp$, much more slowly than the winding law of Eq.~(\ref{eq:wkb}) at late times (Fig.~\ref{fig:drain}c). The time for the tilt of the arriving material to fall below $i_{\mathrm{th}}$ is
\begin{equation}\label{eq:tI}
\tI=1.36\,\tdamp(\RI)\,\ln\frac{1.48\,i_0}{i_{\mathrm{th}}},
\end{equation}
which is $0.95$ yrs at the baseline for $i_{\mathrm{th}}=1^\circ$ (about the latitude half-width of the ridge).

\begin{figure}[!t]
\centering\includegraphics[width=0.9\columnwidth]{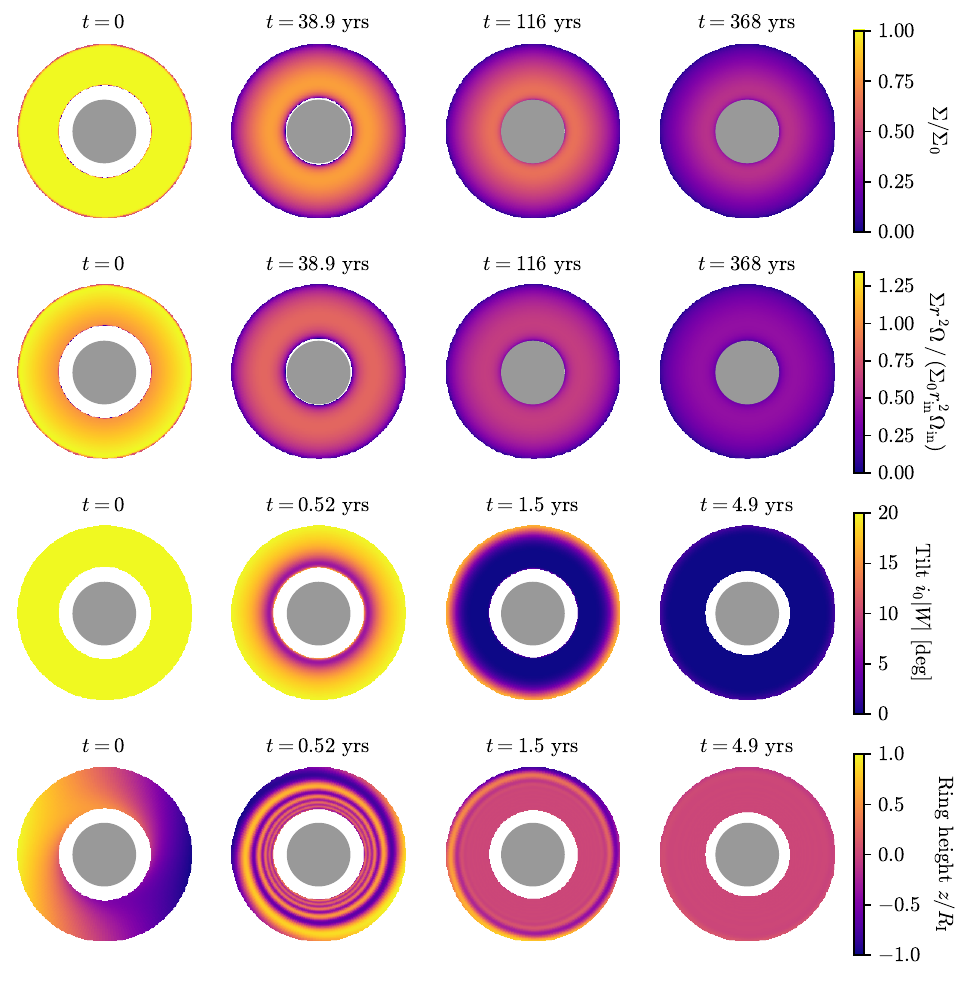}
\caption{Face-on snapshots of the baseline ring ($\Md=10^{18}$ kg, $J_2=0.01$) around Iapetus (gray disk) in the numerical solution. \emph{First row:} Surface density $\Sigma$ in units of its initial value $\Sigma_0$. \emph{Second row:} Angular momentum surface density $\Sigma r^2\Omega$ in units of its initial value at $r_{\mathrm{in}}$. \emph{Third row:} Tilt of the ring plane $i_0|W|$, at earlier times. \emph{Fourth row:} Height of the ring plane above the equator, $z(r,\zeta)=-r\,i_0\,\mathrm{Re}\!\left(We^{-i\zeta}\right)=-r\,i_0|W|\cos(\zeta-\arg W)$, in units of $\RI$, at the same times as the third row (dark below the equator, light above, with the equator at the middle of the scale). The precession of each annulus about the spin axis at its own rate winds the phase $\arg W$ into tight spirals. The ring spreads in both directions and takes $\sim100$ yrs to reach the body, while the tilt is gone from the interior within $\sim2$ yrs, leaving only a thin rim of the outer ring. Differential precession winds up the tilt, which shrinks its radial scale and makes the damping time $\tdamp=0.2$--$1.2$ yrs, short compared with the viscous time of Table~\ref{tab:timescales}. The debris that reaches the body is therefore equatorial, with $\Rc\simeq129$ (Sec.~\ref{sec:regimes}).}\label{fig:snapshots}
\end{figure}

As the ring drains, $\nu_{\mathrm{w}}\propto m^n$ falls and the edge damping slows, so the inclination of the material arriving at time $t$ is
\begin{equation}\label{eq:idep}
i_{\mathrm{dep}}(t)=1.48\,i_0\exp\!\left(-\gamma_{b,0}\int_0^tm(t')^{n/3}\dd t'\right),
\end{equation}
which for $n=2$ is $i_{\mathrm{dep}}=1.48\,i_0\exp\{-\tfrac34\gamma_{b,0}t_0[(1+2t/t_0)^{2/3}-1]\}$, used for $t\ge\tarr$. This edge law is the simplest estimate of the inclination of the material that reaches the body, and we use it to motivate $\Rc$ below. In the full model the first mass to reach the body comes from the spreading front, whose tilt we compute in Sec.~\ref{sec:front}. The numerical solver uses neither the edge law nor the front solution: it solves Eqs.~(\ref{eq:spread}) and~(\ref{eq:tilt}) directly, and its results agree with the front solution. Figure~\ref{fig:snapshots} shows its solution for the baseline ring (Sec.~\ref{sec:numerics}).

\subsection{Coupling and the Three Regimes}\label{sec:regimes}
The reduced system has two slow fields, $\Sigma(r,t)$ and $W(r,t)$, and one fast variable, $c=\chi s\Omega$, eliminated algebraically. The fields are coupled through $\nu_{\mathrm{sh}}(\Sigma,r)$ and $\nu_{\mathrm{w}}(\Sigma,r)$. Warp dissipation also heats the ring (Sec.~\ref{sec:feedback}); we neglect it here, since it acts only for a time $\sim\tdamp\ll t_0$ and moves the threshold masses by $\lesssim50\%$ (Sec.~\ref{sec:map}).

Mass delivery and tilt damping depend on $\Md$ differently: $\tarr\propto\Md^{-n}$ and $\tI\propto\Md^{-n/3}$. Their ratio,
\begin{equation}\label{eq:R}
\Rc\equiv\frac{\tarr}{\tI}=\frac{\Delta^2/(3\nu_{\mathrm{sh},0})}{1.36\,\tdamp(\RI)\ln(1.48\,i_0/i_{\mathrm{th}})}\ \propto\ \Md^{-4/3}J_2^{2/3}f_w^{1/3}\quad(n=2),
\end{equation}
is the ratio of the two times, $\Rc=129$ at the baseline. If $\Rc\ll1$ the mass arrives while the tilt is still large and the deposit is inclined. If $\Rc\sim1$ a substantial part of the deposit is inclined by more than $i_{\mathrm{th}}$. If $\Rc\gg1$ the tilt damps before the first mass arrives and the deposit is equatorial, as the ridge requires. The boundary at $\Rc=1$ is
\begin{equation}\label{eq:Mc}
M_{\mathrm{R}}\simeq3.8\times10^{19}\ \mathrm{kg}\left(\frac{J_2}{0.01}\right)^{1/2}f_w^{1/4},
\end{equation}
which is $1.2\times10^{19}$ kg for $J_2=10^{-3}$. This simplified-model boundary $M_{\mathrm{R}}$ differs from the critical mass $M_{\mathrm{crit}}$ of Sec.~\ref{sec:phase}, which is defined by the front parameter $\Pi_{\mathrm{front}}=\Pi_c$ and calibrated to the solver (Eq.~\ref{eq:Mcrit}). Both scale as $J_2^{1/2}$, and $M_{\mathrm{R}}$ lies between the solver thresholds for the first $3\%$ and $10\%$ of the delivery (Table~\ref{tab:levels}). The ridge mass lies well inside the equatorial regime for $J_2=0.01$ and near the boundary if both $J_2$ and the warp coupling are weak (Sec.~\ref{sec:discussion}).

\subsection{Other Particle-Size Rules}\label{sec:closures}
The particle size enters the model only through $\nu_{\mathrm{sh}}(\Sigma)$ and $\nu_{\mathrm{w}}(\Sigma)$, so a different size rule changes the exponent $n$ and the amplitude $\nu_{\mathrm{sh},0}$ and nothing else. For particles of fixed size $s$ in a dense ring ($\tau_c\gg1$), Eq.~(\ref{eq:chi}) gives $\chi^2=3.35$, $F=1.47$ at $1.5\,\RI$, and
\begin{equation}\label{eq:nufix}
\nu_{\mathrm{sh}}\simeq\frac{3A_dF}{4\rho}\,s\,\Omega\,\Sigma,\qquad n=1,\qquad\varrho\to f_w.
\end{equation}
The front of Sec.~\ref{sec:front} is the same similarity problem with $(f^{n+1})''=-\tfrac12\xi f'$, whose front position is $\xi_{\mathrm f}=-1.2157$ for $n=2$ and $-1.7515$ for $n=1$. The front parameter $\Pi_{\mathrm{front}}$ measures how far the precession winds the tilt across the spreading front by the time the front reaches the body. It is the product of the winding wavenumber $k=\omega_p't$ and the diffusion length $\Lambda=(3\nu_{\mathrm{sh},0}t)^{1/2}$ over which the front spreads, evaluated at the arrival time (Eq.~\ref{eq:Pi}). A small $\Pi_{\mathrm{front}}$ means that the front arrives before the tilt has wound and the deposit is inclined, and a large one that the tilt has wound and damped first. For fixed-size particles it scales as $J_2/(s\Sigma_0)$, so for a given critical value
\begin{equation}\label{eq:Mcfix}
M_{\mathrm{crit}}\propto J_2/s\quad(n=1),\qquad M_{\mathrm{crit}}\propto J_2^{1/2}\quad(n=2).
\end{equation}
For the narrower annulus that an impact produces ($1.5$--$1.87\,\RI$, against $1.5$--$2.82\,\RI$ for the baseline ring; Sec.~\ref{sec:consistency}) at $J_2=0.01$ and $\Pi_c=20$ the fixed-size thresholds are $1.6\times10^{19}$ kg for $1$ km, $9.6\times10^{19}$ kg for $170$ m, and $8\times10^{20}$ kg for $20$ m, against $5.4\times10^{18}$ kg for marginal $Q$; at $J_2=10^{-3}$ the fixed-size values are ten times smaller and the marginal-$Q$ value is $\sqrt{10}$ times smaller. In the reduced analytic model marginal $Q$ therefore has the lowest critical mass for particles smaller than $\sim3$ km, where the fixed-size value falls to $5.4\times10^{18}$ kg, and the fixed-size critical mass falls as the particles grow. Table~\ref{tab:closuretoy} compares this with the full solver.

\begin{table}[!t]
\centering
\caption{Simplified-model front parameter and full-solver inclined deposit (fraction of the ring delivered with tilt above $1^\circ$) for four size rules, for the narrow impact annulus. The simplified model predicts an inclined deposit when $\Pi_{\mathrm{front}}<\Pi_c=20$.\label{tab:closuretoy}}
\begin{tabular}{@{}lcccc@{}}
\toprule
Size rule & $n$ & $\Pi_{\mathrm{front}}$ & Simplified & Full solver\\
\midrule
\multicolumn{5}{c}{$J_2=0.01$, $\Md=2\times10^{19}$ kg}\\[2pt]
Marginal $Q$ & 2 & 1.5 & Inclined & 0.18\\
$s=20$ m & 1 & 813 & Equatorial & 0.00\\
$s=170$ m & 1 & 96 & Equatorial & 0.00\\
$s=1$ km & 1 & 16 & Inclined & 0.35\\
\midrule
\multicolumn{5}{c}{$J_2=10^{-3}$, $\Md=5\times10^{18}$ kg}\\[2pt]
Marginal $Q$ & 2 & 2.3 & Inclined & 0.11\\
$s=20$ m & 1 & 325 & Equatorial & 0.00\\
$s=170$ m & 1 & 38 & Equatorial & 0.15\\
$s=1$ km & 1 & 6.5 & Inclined & 0.50\\
\bottomrule
\end{tabular}
\end{table}

The simplified classification agrees with the full solver in seven of eight cases and fails for $170$ m at $J_2=10^{-3}$, where $\Pi_{\mathrm{front}}=38$ is within a factor of two of $\Pi_c$. The value $\Pi_c=20$ was set for $\varrho=2$--$3$; in a dense fixed-size ring $\varrho\to1$, the tilt at the front falls more slowly with $\Pi$, and the critical $\Pi$ is larger. The full solver also delivers inclined mass for several front-crossing times in this run, which the planar front solution does not describe. The reduced analytic model gives the scaling of the critical mass with $J_2$ and particle size.

\section{Detailed Model: Warp Heating and Two Populations}\label{sec:detailed}
The simplified model treats the ring as one population of equal spheres whose random velocity is set by the local balance of shear heating and collisional cooling, with a tilt that damps without feeding back on that balance. Two effects can alter this: the damping of a warp dissipates energy into the random motions (Sec.~\ref{sec:feedback}), and a ring made by an impact has a distribution of particle sizes (Sec.~\ref{sec:twopop}). The baseline of our paper is the marginal-$Q$ ring without warp heating.

\subsection{Warp Dissipation and Thermal Feedback}\label{sec:feedback}
A warp is a vertical shear between neighboring annuli \citep{PP83,Pringle92,Ogilvie99}. Each annulus orbits in a plane with tilt vector $\bm{\ell}=i_0W(r,t)$, so a particle at azimuth $\zeta$ has vertical velocity $v_z=r\Omega|\bm\ell|\cos(\zeta-\zeta_n)$, where $\zeta_n$ is the azimuth of the line of nodes. Neighboring annuli have different $\bm\ell$ and therefore different $v_z$, and collisions between them dissipate the difference. We model this as a viscous vertical stress, proportional to the radial gradient of $v_z$, with a viscosity chosen so that its torque equals the collisional warp torque of Eq.~(\ref{eq:tilt}). This gives a vertical viscosity $\nu_v=2\nu_{\mathrm{w}}$, equal to the warp viscosity $\nu_2^{\mathrm{P}}$ of \citet{PP83}, and the azimuthally averaged dissipation per unit area is
\begin{equation}\label{eq:warpdiss}
\mathcal D_w=\nu_{\mathrm{w}}\Sigma\,\Omega^2\psi^2,\qquad\psi^2\equiv r^2\left|\partial_r\bm\ell\right|^2 ,
\end{equation}
to be compared with $\tfrac94\nu_{\mathrm{sh}}\Sigma\Omega^2$ for the Keplerian shear. \citet{Pringle92} and \citet{Ogilvie99} identify the inflow that accompanies the twist, and \citet{Ogilvie00} includes the dissipation of the warp in the energy equation of a gaseous disk. For a collisional ring we derive the heating rate from the collisional vertical stress. Adding it to Eq.~(\ref{eq:thermal}),
\begin{equation}\label{eq:thermalw}
\frac{\partial c^2}{\partial t}=\varkappa\Omega^2\left(\nu_{\mathrm{sh}}+c_w\psi_{\mathrm{eff}}^2\,\nu_{\mathrm{w}}\right)-A_c(1-\epsilon^2)\tau_c\Omega c^2,\qquad c_w=\tfrac49,
\end{equation}
where in the winding regime $\psi^2=(i_0\,\tfrac72|\omega_p|\,t)^2|W|^2$. The effective warp is limited by the layer thickness $H=c/\Omega$, which averages out warps shorter than $H$ such that $\psi_{\mathrm{eff}}^2=\psi^2/[1+(kH)^2]$. Setting $\partial_tc^2=0$ as before gives
\begin{equation}\label{eq:chiw}
\chi^2=\frac{Y\,(1+P)}{(1-\epsilon^2)-(1-\epsilon_c^2)\,(1+P/C_t)/(1+\tau_c^2)},\qquad P\equiv c_wf_w\psi_{\mathrm{eff}}^2,
\end{equation}
which reduces to Eq.~(\ref{eq:chi}) for $\psi_{\mathrm{eff}}=0$. For particles of fixed size the denominator vanishes at $\psi_{\mathrm{c}}^2\simeq(0.155+0.672\,\tau_c^2)/f_w$, above which the particles heat until $H$ averages the warp away. In the marginal-$Q$ ring, $\tau_c\propto\chi$, so the root is continuous and a runaway of $\chi$ only shrinks the particles to the floor $s_{\min}$.

Along the winding solution of Eq.~(\ref{eq:wkb}) the local effect for $\Md=10^{18}$ kg is as follows. In the marginal-$Q$ ring the particles shrink from $69$--$660$ m to $1$--$7$ m, the velocity stays at the marginal-stability value of Eq.~(\ref{eq:sQ}) ($c=0.08$--$0.3$ m/s), the viscosity falls by factors of $\sim30$--$60$ at the inner radii, and the warp then damps more slowly at the inner edge, lengthening $\tI$ by a factor of $2$--$3$ for the masses of interest. For fixed size $170$ m the particles cannot shrink, $c$ rises to $19$--$64$ m/s and the viscosities increase by $\sim10^4$ at the peak of the heating, which shortens $\tI$ by a factor of $3$--$30$ and brings $H/r$ to $0.1$--$0.2$, the edge of the thin-ring approximation. The two size rules therefore bracket the effect. The final results do not use this local estimate, because the first debris to reach the body comes from the front (Sec.~\ref{sec:front}).

We tested the heating in two other ways. First, in the front solution of Sec.~\ref{sec:front}, we applied the heating to $\nu_{\mathrm{w}}$ and left $\nu_{\mathrm{sh}}$ (and hence the density front) unchanged. For $\Md=3\times10^{19}$ kg ($\Pi_{\mathrm{front}}=13.7$) and $\varrho=2.5$, within the range $2.0$--$3.5$, the tilt at the front is higher with the heating than without it at the same $\varrho$, $|W|=0.85$ against $0.32$ ($17^\circ$ against $6.4^\circ$), as the local estimate indicates. Second, in the full solver with the heating acting on both viscosities, the runs complete and the threshold masses move by $\lesssim50\%$ (Sec.~\ref{sec:map}), and the transition remains. The local feedback estimate gives $\Rc=49$ at $10^{18}$ kg for marginal $Q$ ($129$ without heating) and crosses $\Rc=1$ at $2.8\times10^{19}$ kg ($3.8\times10^{19}$ kg without). This is not the $\Md^{-4/3}$ extrapolation of $\Rc=49$ ($1.9\times10^{19}$ kg), because the heating depends on the ring mass. The estimate changes only $\nu_{\mathrm{w}}$, which slows the damping and lowers the threshold; in the full solver the heating also lowers $\nu_{\mathrm{sh}}$, which delays the front and raises it (Sec.~\ref{sec:map}).

\subsection{Two Populations}\label{sec:twopop}
An impact produces a range of particle sizes. We represent it by small (S) and large (L, $s_L=100\,s_S$) populations of the same density and restitution, with mass fractions $f_S=1-f_L$ and one-dimensional dispersions $\sigma_S$ and $\sigma_L$. Each obeys the balance of Eq.~(\ref{eq:thermalw}) generalized to pairs, with gravitational stirring and dynamical friction in the form of \citet{GLS04a}. The dispersions relax in hours, much faster than $\Sigma$ and the tilt change, so we set their time derivatives to zero. The small particles, with $10^{-6}$ of the mass of a large one, act as a drag on the large ones, enhancing their cooling by
\begin{equation}\label{eq:delta}
\delta=\frac{1}{1-\epsilon}\frac{f_S}{f_L}=0.20\quad(f_L=0.91,\ \epsilon=0.5),
\end{equation}
so that the balance of L is Eq.~(\ref{eq:chi}) with $(1-\epsilon^2)\to(1-\epsilon^2)(1+\delta)$ and $\Sigma\to f_L\Sigma$.

\label{sec:size2}The size of the large population is set by the two-fluid stability criterion of \citet{JS84}, at the same stability level as one population. With $Q_{2f}^{-1}=\max_k\sum_i2\pi Gk\Sigma_i/(\Omega^2+k^2\sigma_i^2)$, normalized so that one population has $Q_{2f}=\sigma\Omega/(\pi G\Sigma)$, the criterion is $Q_{2f}=2\times3.36/\pi$. The viscosities of the ring are then $\nu_{\mathrm{sh},\mathrm{tot}}=K_{\mathrm{sh}}\nu_{\mathrm{sh},1}$ and $\nu_{\mathrm{w},\mathrm{tot}}=K_{\mathrm{w}}\nu_{\mathrm{w},1}$, where $\nu_{\mathrm{sh},1}$ and $\nu_{\mathrm{w},1}$ are those of one population at the same $\Sigma$, and for $f_L=0.8$--$0.97$ and $r=\RI$--$2.5\,\RI$
\begin{equation}\label{eq:KT}
K_{\mathrm{sh}}=0.97\text{--}1.17,\qquad K_{\mathrm{w}}=0.82\text{--}1.10,
\end{equation}
independent of $\Sigma$ and nearly independent of $s_S/s_L$ between $1/30$ and $1/300$. The ring with two populations thus has the viscosity of the single-population ring to $\pm20\%$.

\label{sec:partition}Each component of the surface density spreads with the effective viscosity $\nu_{\mathrm{sh},i}^{\mathrm{eff}}=(1-\beta)\nu_{\mathrm{sh},\mathrm{tot}}+\beta\nu_{\mathrm{sh},i}$. We adopt $\beta=0$, for which the populations move together and the ring spreads with $\nu_{\mathrm{sh},\mathrm{tot}}$. The second population enters $\Rc$ only through $K_{\mathrm{sh}}$ and $K_{\mathrm{w}}$,
\begin{equation}\label{eq:Rtwo}
R_{\mathrm{dep,2pop}}=\Rc\,K_{\mathrm{sh}}^{-1}K_{\mathrm{w}}^{1/3},
\end{equation}
which changes $\Rc$ by $\lesssim6\%$ at $f_L=0.91$ for marginal $Q$ and moves no ring of $10^{18}$ kg out of the equatorial regime.

\section{Numerical Method and Results}\label{sec:numerics}
The processes of Secs.~\ref{sec:toy} and~\ref{sec:detailed} span hours to centuries (Table~\ref{tab:timescales}), so we eliminate the fast ones analytically and integrate only the slow ones. In every cell and at every step the velocity dispersion is set by the algebraic balance of Eq.~(\ref{eq:chi}), giving $\nu_{\mathrm{sh}}(\Sigma,r)$ and $\nu_{\mathrm{w}}(\Sigma,r)$ for a single population with Toomre-regulated size (the $\beta=0$ baseline of Sec.~\ref{sec:partition}, which changes thresholds by $\lesssim5\%$). Nodal precession, with a period of days to months, is applied as an exact rotation of $W$. The surface density $\Sigma(r,t)$ and the tilt $W(r,t)$ are integrated together.

\subsection{Scheme}\label{sec:stepping}
Equation~(\ref{eq:spread}) is solved in conservative finite-volume form on a grid whose cell width increases geometrically from $500$ m at the body, with zero flux at both edges. Because $\nu_{\mathrm{sh}}\propto\Sigma^2$, the equation is a degenerate diffusion equation with a front that moves at finite speed. We therefore use a backward-Euler step with $\nu_{\mathrm{sh}}$ evaluated at the mean of the old and new $\Sigma$ and iterated to convergence. This is the modified Picard scheme of \citet{Celia90}, developed for the Richards equation of unsaturated flow in soils, a degenerate nonlinear diffusion equation of the same type, for which it conserves mass and moves the front at the correct speed. The step is limited so that no cell changes its mass by more than $10\%$. 

The tilt is carried with the mass: in each cell we evolve the tilt moment $T=m_{\mathrm{c}}W$, with $m_{\mathrm{c}}$ the mass of the cell, using the mass fluxes, so that a cell that empties and refills takes the tilt of the material that enters it, and the delivered tilt is that of the innermost occupied cell. No torque is applied at the body, since the flux $\nu_{\mathrm{w}}\Sigma\,\partial_rW$ vanishes with $\Sigma$ \citep{Pringle92}. The tilt equation is advanced by Strang splitting \citep{Strang68} (half rotation, Crank--Nicolson diffusion \citep{CN47} with harmonic-mean face diffusivities, half rotation). The step is also limited to $0.3\%$ of the local damping time and of the elapsed time, which resolves the growth of the winding wavenumber near the front tip. Mass delivered to the body, and lost through the outer edge $\rb$, is accumulated from the fluxes of the discrete operator, so mass is conserved to round-off, and a deposit is called inclined if the tilt of the innermost cell exceeds $1^\circ$. Runs stop when $1\%$ of the ring remains. The unheated and heated sweeps of Sec.~\ref{sec:consistency} differ in the tilt-step scheme and tolerances, and the heated runs at $J_2=10^{-3}$ use looser step limits than the other heated runs, so the heated and unheated thresholds are compared to the spacing of the heated runs ($\sim30\%$).

\subsection{Tilt at the Front of the Spreading Ring}\label{sec:front}
The winding law of Eq.~(\ref{eq:wkb}) treats each radius as an independent wave. It fails at the leading edge of the spreading ring, where $\Sigma$ and $\nu_{\mathrm{w}}$ vanish within a winding wavelength, and the first mass to reach the body comes from that edge. A local, planar version of the coupled problem is solved by similarity. With $\nu_{\mathrm{sh}}=\sigma\Sigma^2$, $x=r-\RI$, and a ring edge at $x_e=0.5\,\RI$, the spreading equation is $\partial_t\Sigma=3\sigma\,\partial_x^2\Sigma^3$, and with $\Lambda(t)=(3\nu_{\mathrm{sh},0}t)^{1/2}$, $\Sigma=\Sigma_0f(\xi)$, and $\xi=(x-x_e)/\Lambda$,
\begin{equation}\label{eq:simf}
(f^3)''=-\tfrac12\xi f',\qquad f\to1\ (\xi\to\infty),\qquad f=0\ (\xi<\xi_f).
\end{equation}
This is the similarity problem of nonlinear diffusion with a finite-speed front \citep{Barenblatt96,Vazquez07,Pringle81,Pringle91}, with $\xi_f=-1.2157$. The front reaches the body at
\begin{equation}\label{eq:tfront}
t_{\mathrm{front}}=\frac{x_e^2}{3\nu_{\mathrm{sh},0}\,\xi_f^2}.
\end{equation}
For $\omega_p$ linear in $x$ with slope $\omega_p'$, Eq.~(\ref{eq:tilt}) with advection by the inflow becomes, in $\xi$ and $u=\ln t$,
\begin{equation}\label{eq:simw}
\partial_uW=\frac{\varrho}{3}\frac1f\partial_\xi\!\left(f^3\partial_\xi W\right)+\left(\tfrac12\xi+3ff'\right)\partial_\xi W+i\,\Pi\,\xi\,W,
\end{equation}
with $W=1$ initially and $W\to\exp(i\Pi\xi-\varrho\Pi^2/9)$ far behind the front. This is a winding wave that diffusion damps, and it is the winding law of Eq.~(\ref{eq:wkb}) in front variables, since $\varrho\Pi^2/9=\nu_{\mathrm{w}}\omega_p'^2t^3/3$. The time enters only through
\begin{equation}\label{eq:Pi}
\Pi(t)=\omega_p'\sqrt{3\nu_{\mathrm{sh},0}}\,t^{3/2},\qquad\Pi_{\mathrm{front}}=\frac{\omega_p'x_e^3}{3\nu_{\mathrm{sh},0}|\xi_f|^3}.
\end{equation}
We evaluate $\nu_{\mathrm{sh},0}$ at the inner edge of the ring, $x_e=r_{\mathrm{in}}-\RI$, and $\omega_p'$ as the slope of $\omega_p$ between $1.15$ and $1.25\,\RI$, in the gap that the front crosses, which gives $\omega_p'$ at $1.2\,\RI$. All values of $\Pi_{\mathrm{front}}$ in this paper use these choices.
The front is a material point ($\nu_{\mathrm{w}}\propto f^2\to0$ and the advection term vanishes there), so it carries its tilt with it, and the amplitude at the front falls only as $\exp(-c\Pi)$ with $c\simeq0.07$ for $\varrho=2$ and $\Pi=10$--$30$, compared with $\exp(-\varrho\Pi^2/9)$ in the interior. At $\Pi=26$ and $\varrho=2$ the tip has $|W|=0.17$ while the interior has $<10^{-60}$. The tilt of the first mass to arrive is therefore larger than the winding law gives by many orders of magnitude, and it depends only on $\Pi_{\mathrm{front}}$ and $\varrho$. For $\Md=3\times10^{19}$ kg and $J_2=0.01$, $\Pi_{\mathrm{front}}=13.7$, and $\varrho=3.0$--$3.5$, the values at $\sim1.5\,\RI$ where the first mass originates, give $|W|=0.21$--$0.25$ ($4.1^\circ$--$5.1^\circ$) at the tip, and the solver gives $4.4^\circ$ for the first $1\%$ delivered. The front solution is local and planar and holds only until the front reaches the body; the full solver gives the later delivery.

\subsection{Tests}\label{sec:validation}
The tilt step reproduces the exact winding law $\exp(-\nu_{\mathrm{w}}\omega_p'^2t^3/3)$ of a uniform ring over six decades in amplitude, and the surface density and the arrival time of the front agree with the similarity solution to $5\%$. In rings whose edge is at $0.02$--$0.05$ of the body radius the tip tilt agrees with Eq.~(\ref{eq:simw}) to $6$--$15\%$, the difference scaling with $x_e/r$ as expected from the curvature that the planar solution omits. The advection of the tilt by the inflow matters: without it the planar solution is wrong by a factor of $3$ at $\Pi=12$. For Iapetus $x_e/r\simeq0.3$, so Eq.~(\ref{eq:simw}) is accurate to a factor of order unity, and all quantitative results use the solver. In the baseline run (Fig.~\ref{fig:snapshots}) the first $0.1\%$ of the ring arrives at $0.78\,t_{\mathrm{front}}$ and at $0.53\,\tarr$ (Eq.~\ref{eq:tarr}).

The delivered tilt converges as the step limits are tightened with the size of the first cell: a first cell of $500$ m with limits of $0.003$ gives $4.4^\circ$ for the first $1\%$, within $10\%$ of the value at $125$ m, and reruns at $250$ m with tighter limits change $M_{1/2}$ by $\le7\%$. The thresholds below are therefore good to $\sim10\%$, and delivered masses before $\sim\tarr$ to $\pm10\%$.

The inner boundary condition is an assumption, and we vary it. For $2\times10^{19}$ kg and $J_2=0.01$ the torque-free outflow gives inclined fractions of $0.52$, $0.17$, and $0.05$ for the first $1\%$, $3\%$, and $10\%$ delivered. Adding the outward drift of the tilt direction \citep{Pringle92} raises them by $8$--$20\%$. A wall that forces zero tilt at the body lowers them by a factor of $2.5$, but it would require the body to exert a torque on the ring plane, so we do not use it.

\subsection{Ring-Mass Map}\label{sec:map}
We ran the solver for ring masses between $10^{18}$ and $2\times10^{20}$ kg, for $J_2=0.01$ and $10^{-3}$, from the baseline annulus ($1.5$--$2.82\,\RI$, $i_0=20^\circ$, Toomre-regulated size), without warp heating, and recorded the fraction $f_{\mathrm{inc}}$ of the delivered mass with tilt above $i_{\mathrm{th}}=1^\circ$ for the first $1\%$, $3\%$, and $10\%$ of the ring to arrive. The threshold of $1^\circ$ is comparable to the latitude half-width of the ridge ($10$ km on a body of radius $734$ km is $0.8^\circ$).

The outcome switches from equatorial to inclined over a factor of $3$--$5$ in ring mass. For the first $3\%$ of the delivery $M_{1/2}=2.7\times10^{19}$ kg at $J_2=0.01$ and $7.1\times10^{18}$ kg at $10^{-3}$, and for the first $10\%$ the values are $3.7\times10^{19}$ and $1.2\times10^{19}$ kg. The first $3\%$ and $10\%$ of the delivery bracket the earliest debris, which carries the largest tilt, and their thresholds differ by a factor of only $1.4$--$1.7$ in mass, so the outcome changes little with where the delivered fraction is truncated. The ratio between the two $J_2$ is $3.1$--$3.8$, close to the $J_2^{1/2}$ of $\Pi_{\mathrm{front}}\propto J_2\Sigma^{-2}$. At $M_{1/2}$ the front parameter is $\Pi_{\mathrm{front}}=17$ and $25$ for the first $3\%$ and $9$ and $8.6$ for the first $10\%$, so a single critical value describes each threshold to $\pm10\%$ in mass. We adopt $\Pi_c=20$ (first $3\%$) and $\Pi_c=9$ (first $10\%$), with a particle density of $10^3$ kg/m$^3$ for every body, and test them on the other moons in Sec.~\ref{sec:moons}.

We repeated the map with the warp heating of Sec.~\ref{sec:feedback} acting on both viscosities (first $3\%$: $2.7\to3.2\times10^{19}$ kg at $J_2=0.01$ and $0.71\to1.05\times10^{19}$ kg at $10^{-3}$; first $10\%$: $3.7\to3.7$ and $1.2\to1.2\times10^{19}$ kg). It shifts the first-$10\%$ threshold by $\le3\%$ and the first-$3\%$ threshold by $+19\%$ and $+48\%$, comparable to the spacing of the heated runs ($\sim30\%$) and to their sensitivity to the step limit. The data show that the heating moves the threshold by at most $\sim50\%$ and leave the $J_2^{1/2}$ scaling unchanged. The shift is upward, opposite to the local estimate of Sec.~\ref{sec:feedback}, because the solver also heats $\nu_{\mathrm{sh}}$. For $2\times10^{19}$ kg and $J_2=0.01$ the first $1\%$ of the delivery of the baseline annulus arrives $\sim10\%$ later with heating ($0.158$ yrs against $0.144$ yrs), and heating $\nu_{\mathrm{sh}}$ alone gives the same tilt as heating both viscosities, $1.8$ times below the unheated value (a test run at lower resolution than the thresholds of this section). The later arrival raises $\Pi_{\mathrm{front}}$ and lowers the tip tilt.

A ridge of $\sim10^{18}$ kg needs a ring of $\Md=3.5\times10^{18}$ kg from the baseline annulus ($f_{\mathrm{in}}=0.283$), a factor of $2$ below $M_{1/2}$ for $J_2=10^{-3}$ and $8$ below it for $J_2=0.01$ (first $3\%$). The narrower annulus of an impact needs $1.8\times10^{18}$ kg ($f_{\mathrm{in}}=0.56$, Sec.~\ref{sec:chain}). At these masses the tilt winds out before the debris reaches the body, and the deposit is equatorial. A deposit that records the initial inclination requires a ring several to ten times heavier than the ridge needs.

The simplified model and the full solver give the same outcome and nearly the same threshold (Table~\ref{tab:levels}). The condition $\Rc=1$ falls at $3.8\times10^{19}$ kg for $J_2=0.01$ and $1.2\times10^{19}$ kg for $10^{-3}$, between the solver values for the first $3\%$ and the first $10\%$ of the delivery. Warp heating changes these values by at most $\sim50\%$ in either model, and the two-population correction by less than $5\%$, since $\Rc\propto\Md^{-4/3}$ and the correction to $\Rc$ is $\lesssim6\%$. All three give the same $J_2^{1/2}$ dependence, and in all three a ring of $3.5\times10^{18}$ kg, the mass a ridge of $10^{18}$ kg needs from the baseline annulus, delivers no inclined debris.

\begin{table}[!t]
\centering
\caption{Ring mass [$10^{19}$ kg] at which the delivered debris switches from equatorial to inclined, from the simplified model, the full solver for one population, and the two-population correction. The solver rows give the first $3\%$ and $10\%$ of the delivery.}\label{tab:levels}
\begin{tabular}{@{}lcc@{}}
\toprule
Model & $J_2=0.01$ & $J_2=10^{-3}$\\
\midrule
Simplified model, $\Rc=1$ (Eq.~\ref{eq:Mc}) & 3.8 & 1.2\\
Solver, no heating, $3\%$ / $10\%$ & 2.7 / 3.7 & 0.71 / 1.2\\
Solver, with heating, $3\%$ / $10\%$ & 3.2 / 3.7 & 1.05 / 1.2\\
Simplified model with heating (Sec.~\ref{sec:feedback}) & 2.8 & 0.88\\
Two-population correction & $\lesssim5\%$ & $\lesssim5\%$\\
\bottomrule
\end{tabular}
\end{table}

\subsection{Tide}\label{sec:tidetest}
The tide of Saturn adds $-\tfrac34n^2/\Omega$ to the nodal precession rate. Runs with and without it for Rhea, Tethys, and Iapetus, each with a ring of $5.5\times10^{-4}$ of the body's mass, differ in the arrival time and delivered fraction by less than $2\%$, and for Iapetus near threshold it changes $M_{1/2}$ by $\lesssim10\%$ ($2.9\times10^{19}$ and $3.4\times10^{19}$ kg for the first $3\%$ and $10\%$, Table~\ref{tab:moons}). We neglect it for Iapetus and include it for the inner moons (Sec.~\ref{sec:moons}).

\section{Initial Conditions from an Impact Debris Cloud}\label{sec:ic}
The preceding sections start from a flat ring of given mass. Here we ask what mass and geometry an impact can supply. The ejecta mass--velocity law is that of \citet{HH11}, with coefficients as quoted by \citet{HG20}; the energy bound, launch geometry, and flattening time are our own estimates, good to an order of magnitude.

\subsection{Ejecta That Remain Bound}\label{sec:window}
Ejecta launched below the escape speed $v_{\mathrm{esc}}=(2GM_{\mathrm{I}}/\RI)^{1/2}=573$ m/s return to the surface, and ejecta launched far above it leave the Hill sphere. A particle stays inside the Hill region if its Jacobi energy is below that of the $L_1$ point \citep{MD99}, which gives $v<v_{\mathrm{high}}$ with
\begin{equation}\label{eq:vhi}
v_{\mathrm{high}}^2=v_{\mathrm{esc}}^2\left(1-\frac{3}{2}\frac{\RI}{r_H}\right),\qquad r_H=\left(\frac{GM_{\mathrm{I}}}{3n^2}\right)^{1/3},
\end{equation}
where $n$ is the orbital mean motion of Iapetus. For Iapetus $r_H=49\,\RI$ and $v_{\mathrm{high}}=0.985\,v_{\mathrm{esc}}$. Ejecta slower than $v_{\mathrm{low}}=\varepsilon v_{\mathrm{esc}}$ return, so the ejecta with $v_{\mathrm{low}}<v<v_{\mathrm{high}}$ form the bound window. Here $\varepsilon$ is a free parameter of our calculation, distinct from the restitution coefficient $\epsilon$, and we use $0.90$--$0.98$.

The cumulative mass of ejecta faster than $v$ is $M(>v)=C_m\,m\,(v/U)^{-3\mu}$ for an impactor of mass $m$ and speed $U$ \citep{HH11}, with $\mu=0.55$ for non-porous rock and ice and $C_m\simeq0.14$ \citep{HG20}. For $U\simeq v_{\mathrm{esc}}$ the window lies at $v/U\simeq0.9$--$0.985$, beyond what the excavation flow can supply, so we bound it with the ejecta energy, $M(>v_{\mathrm{low}})\le\eta\,m\,(U/v_{\mathrm{low}})^2$, taking $\eta=0.1$ (our estimate; diameters scale as $\eta^{-1/3}$). The bound mass is
\begin{equation}\label{eq:Msurv}
M_{\mathrm{surv}}=\frac{\eta\,f_{\mathrm{up}}\,w(\varepsilon)\,m}{\varepsilon^2}\left(\frac{U}{v_{\mathrm{esc}}}\right)^2,\qquad w=1-\left(\frac{v_{\mathrm{high}}}{v_{\mathrm{low}}}\right)^{-3\mu},
\end{equation}
where $f_{\mathrm{up}}\le1$ is the fraction of the ejecta cone above the local horizon, and $w=0.138$, $0.058$, and $0.008$ for $\varepsilon=0.90$, $0.95$, and $0.98$. The window holds only a small part of the fast ejecta, so the impactor must be large: for $U=v_{\mathrm{esc}}$ and a rock impactor, $10^{18}$ kg of bound debris needs a diameter of $350$, $480$, and $930$ km. At the speeds of Saturn-orbiting impactors, $U\gtrsim5$ km/s (the escape speed from Saturn at the orbit of Iapetus is $4.6$ km/s), the window lies at $v/U\simeq0.1$, where the power law applies directly and gives $M_{\mathrm{surv}}=0.8$, $0.31$, and $0.04\,m$ for the three values of $\varepsilon$. \citet{HG20} found that the point-source law can overestimate the escaping mass by up to a factor of $70$ for $U\lesssim12\,v_{\mathrm{esc}}$, so the impactor sizes are lower limits.

\subsection{Geometry of the Ring}\label{sec:torus}
\begin{figure*}[t]
\centering\includegraphics[width=0.85\textwidth]{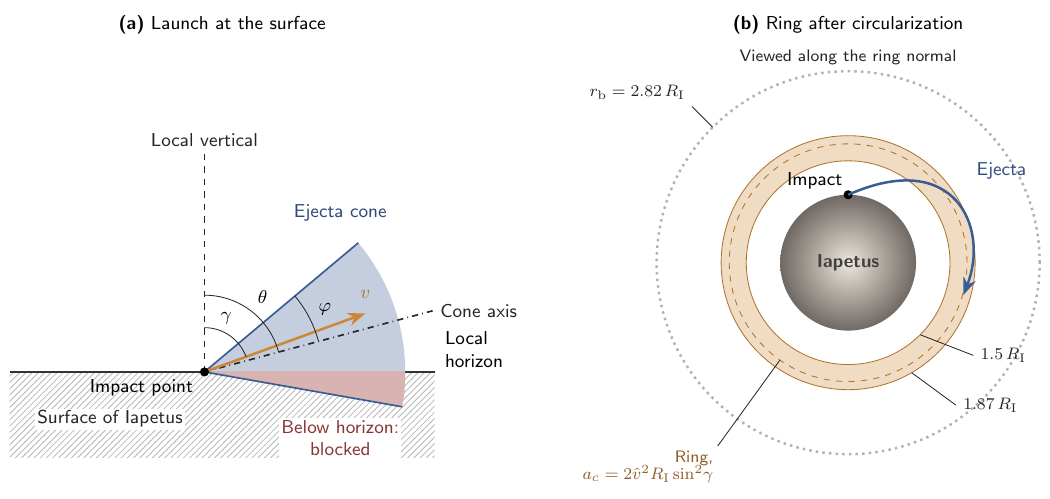}
\caption{Geometry of the impact debris. (a) Ejecta leave the impact point inside a cone of half-angle $\varphi$ whose axis makes an angle $\theta$ with the local vertical. The part of the cone below the local horizon is blocked. A particle launched at speed $v$ and zenith angle $\gamma$ has specific angular momentum $h=\RI v\sin\gamma$. (b) Collisions dissipate energy at fixed angular momentum, so each particle settles onto the circular orbit with its launch angular momentum, of radius $a_c=2\hat v^2\RI\sin^2\gamma$ (Eq.~\ref{eq:ac}). For $\varepsilon=0.95$ and a nearly horizontal cone, $90\%$ of the ring mass lies between $1.5$ and $1.87\,\RI$. The dotted circle is the outer boundary $\rb$ of the viscous zone (Eq.~\ref{eq:rb}). The angles in panel (a) are schematic.}\label{fig:impactgeom}
\end{figure*}
A particle launched with speed $v=\hat v\,v_{\mathrm{esc}}$ and zenith angle $\gamma$ has specific angular momentum $h=\RI v\sin\gamma$. Collisions of smooth spheres conserve the angular momentum of the debris about the body and dissipate the energy of the relative motion within $t_{\mathrm{flat}}$ (Sec.~\ref{sec:flatten}), minutes to hours, whereas angular momentum is redistributed only by viscous spreading over months to years, which drives the ring toward the minimum-energy state at fixed angular momentum \citep{LBP74}. We therefore assume that the debris first relaxes to circular orbits that keep the launch distribution of $h$ (Fig.~\ref{fig:impactgeom}), each of radius
\begin{equation}\label{eq:ac}
a_c=2\hat v^2\RI\sin^2\gamma .
\end{equation}
The orbit clears the surface only for $\gamma>\arcsin(1/\sqrt2\hat v)\simeq47^\circ$, which selects ejecta that land beyond the antipode. The largest orbit, from a horizontal launch at $v_{\mathrm{high}}$, has $a_c=1.94\,\RI$. For $\varepsilon=0.95$ and a nearly horizontal cone ($\theta=80^\circ$--$90^\circ$, $\varphi=20^\circ$--$30^\circ$), $90\%$ of the ring mass lies between $1.5$ and $1.87\,\RI$, with a mean radius of $1.75\,\RI$. Cones closer to the vertical give broader, closer rings with only half the mass in ring-forming orbits. The inner edge of $1.5\,\RI$ of the baseline ring is therefore that of a nearly horizontal launch. The orbital planes form a fan of vertical half-thickness $400$--$500$ km until collisions flatten it, and the ring normal is set by the heading of the cone (an equatorial ring needs a nearly east--west heading from a low-latitude site).

\subsection{Flattening of the Initial Fan}\label{sec:flatten}
The fan has half-thickness $Z_{\mathrm{f}}\simeq400$ km at the semimajor axis $a=1.75\,\RI$, so $10^{18}$ kg is a dilute cloud of density $\rho_c\simeq0.6$ kg/m$^3$ with relative speed $v_{\mathrm{rel}}\sim v_KZ_{\mathrm{f}}/a\simeq100$ m/s, with $v_K$ the circular speed. A particle of radius $s$ and density $\rho$ collides with a cross section $\pi(2s)^2$ at the rate $3\rho_cv_{\mathrm{rel}}/(\rho s)$, so the collision time is $t_{\mathrm{coll}}=\rho s/(3\rho_cv_{\mathrm{rel}})$, which is $5.6$ s for $s=1$ m and $5.6\times10^3$ s for $1$ km. Each collision removes up to the fraction $1-\epsilon^2$ of the relative kinetic energy \citep{GT78}, the same dissipation that sets the cooling time of Sec.~\ref{sec:fast}, so the vertical dispersion decays in $t_{\mathrm{flat}}\sim t_{\mathrm{coll}}/(1-\epsilon^2)=1.3\,t_{\mathrm{coll}}$ for $\epsilon=0.5$. The fan of a $10^{18}$ kg ring therefore flattens in $\sim10$ min for $s=100$ m and $\sim2$ h for $1$ km, and $t_{\mathrm{coll}}\propto1/\Md$ makes it $20$ times faster at $2\times10^{19}$ kg. This is short compared with the arrival time and with the precession period at $1.5\,\RI$ ($39$ d), so the ring starts as a single plane at $i_0$. This agrees with the quick collisional damping to a disk assumed by \citet{Levison11} and with the collapse of an impact torus into a thin equatorial disk on a timescale comparable to the orbital period found for the debris of Phobos and Deimos \citep{Hyodo17b}. The collisions at $100$ m/s also fragment particles, so the sizes should be regulated by the balance of Sec.~\ref{sec:size2}, with the initial excess dispersion decaying in a few collision times.

\subsection{Consequence for the Baseline Ring}\label{sec:consistency}
The baseline of Secs.~\ref{sec:toy} and~\ref{sec:detailed} is uniform between $1.5\,\RI$ and $\rb=2.82\,\RI$. The impact ring is narrower ($1.5$--$1.87\,\RI$), so Eq.~(\ref{eq:pabs}) gives an inward fraction $f_{\mathrm{in}}=0.56$, twice the baseline $0.283$, and its surface density is $4.6$ times higher ($4.7\times10^5$ kg/m$^2$ per $10^{18}$ kg), so it is delivered faster and has less time to damp its tilt. We therefore reran the solver from the narrow annulus at $J_2=0.01$ without warp heating (Table~\ref{tab:narrow}). The first $1\%$ arrives in $8.3$ yrs at $10^{18}$ kg, against $60$ yrs for the first $0.1\%$ of the baseline ring, and the critical masses fall to $M_{1/2}=5.7\times10^{18}$, $7.4\times10^{18}$, and $1.2\times10^{19}$ kg for the first $1\%$, $3\%$, and $10\%$, a factor of $3.0$--$3.6$ below the baseline. We therefore use the narrow-annulus thresholds for impact rings and the baseline thresholds for a broad accreted disk. At $J_2=5\times10^{-3}$, $3\times10^{-3}$, and $10^{-3}$ the first-$3\%$ threshold is $5.2$, $4.1$, and $2.3\times10^{18}$ kg, following the $J_2^{1/2}$ scaling of Eq.~(\ref{eq:Mcrit}).

\begin{table}[!t]
\centering\small\setlength{\tabcolsep}{4pt}
\caption{Fraction of the delivered mass with tilt above $1^\circ$ for the narrow impact annulus ($1.5$--$1.87\,\RI$, $J_2=0.01$, no warp heating), for the first $1\%$, $3\%$, and $10\%$ of the ring delivered, with the arrival time of the first $1\%$.}\label{tab:narrow}
\begin{tabular}{lcccc}
\toprule
$\Md$ [kg] & $t_{1\%}$ [yrs] & 1\% & 3\% & 10\%\\
\midrule
$10^{18}$ & 8.3 & 0 & 0 & 0\\
$3\times10^{18}$ & 0.93 & 0 & 0 & 0\\
$5\times10^{18}$ & 0.33 & 0.19 & 0.06 & 0.02\\
$7\times10^{18}$ & 0.17 & 1.00 & 0.41 & 0.12\\
$10^{19}$ & 0.083 & 1.00 & 1.00 & 0.32\\
$2\times10^{19}$ & 0.021 & 1.00 & 1.00 & 1.00\\
\bottomrule
\end{tabular}
\end{table}

\begin{figure*}[!t]
\centering
\includegraphics[width=0.9\textwidth]{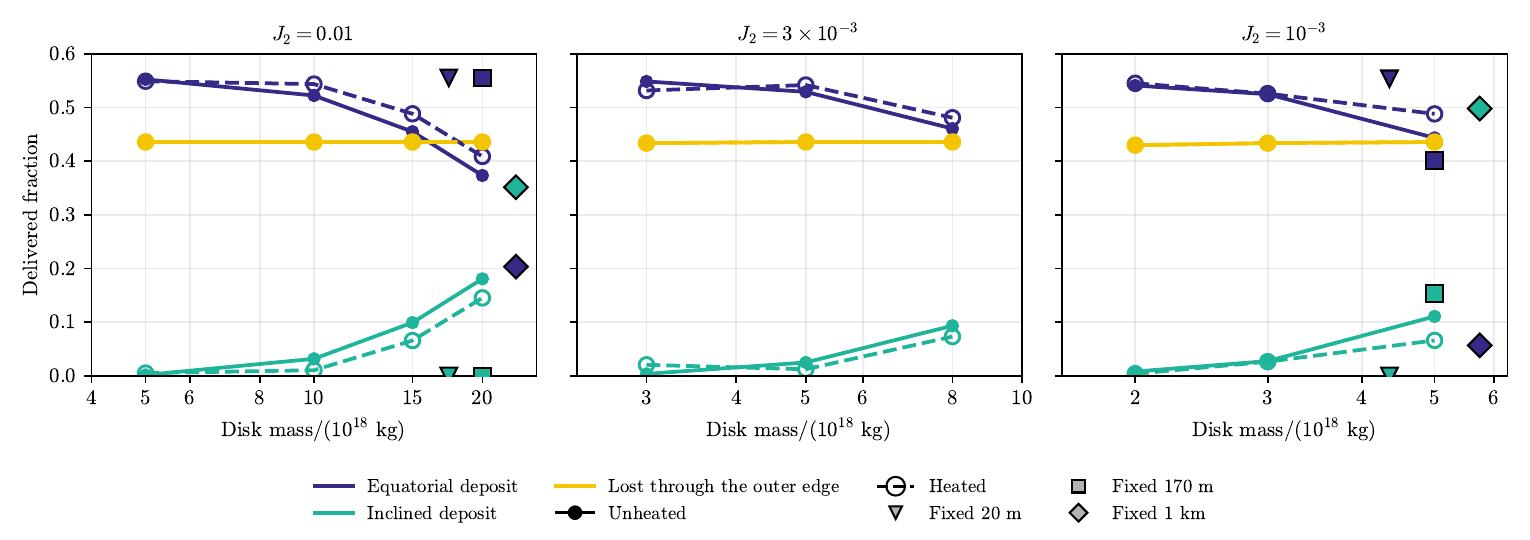}
\caption{Fate of the whole ring against ring mass, for the narrow impact annulus ($1.5$--$1.87\,\RI$, $i_0=20^\circ$) at three values of $J_2$. Curves are the fractions of the initial ring mass deposited on the body with a tilt below $1^\circ$ (equatorial), deposited with a tilt above $1^\circ$ (inclined), and lost through the outer edge. Solid lines with filled symbols are runs without warp heating and dashed lines with open symbols are runs with it. Runs stop at $1\%$ of the ring remaining or at $3\times10^4$ yrs. Filled symbols with black outlines are unheated runs with a fixed particle size of $20$ m (triangles), $170$ m (squares), and $1$ km (diamonds), at one ring mass for each of $J_2=0.01$ and $10^{-3}$ and offset horizontally for clarity; purple is the equatorial and teal the inclined fraction.}
\label{fig:sweep}
\end{figure*}

\begin{figure*}[!t]
\centering
\includegraphics[width=0.75\textwidth]{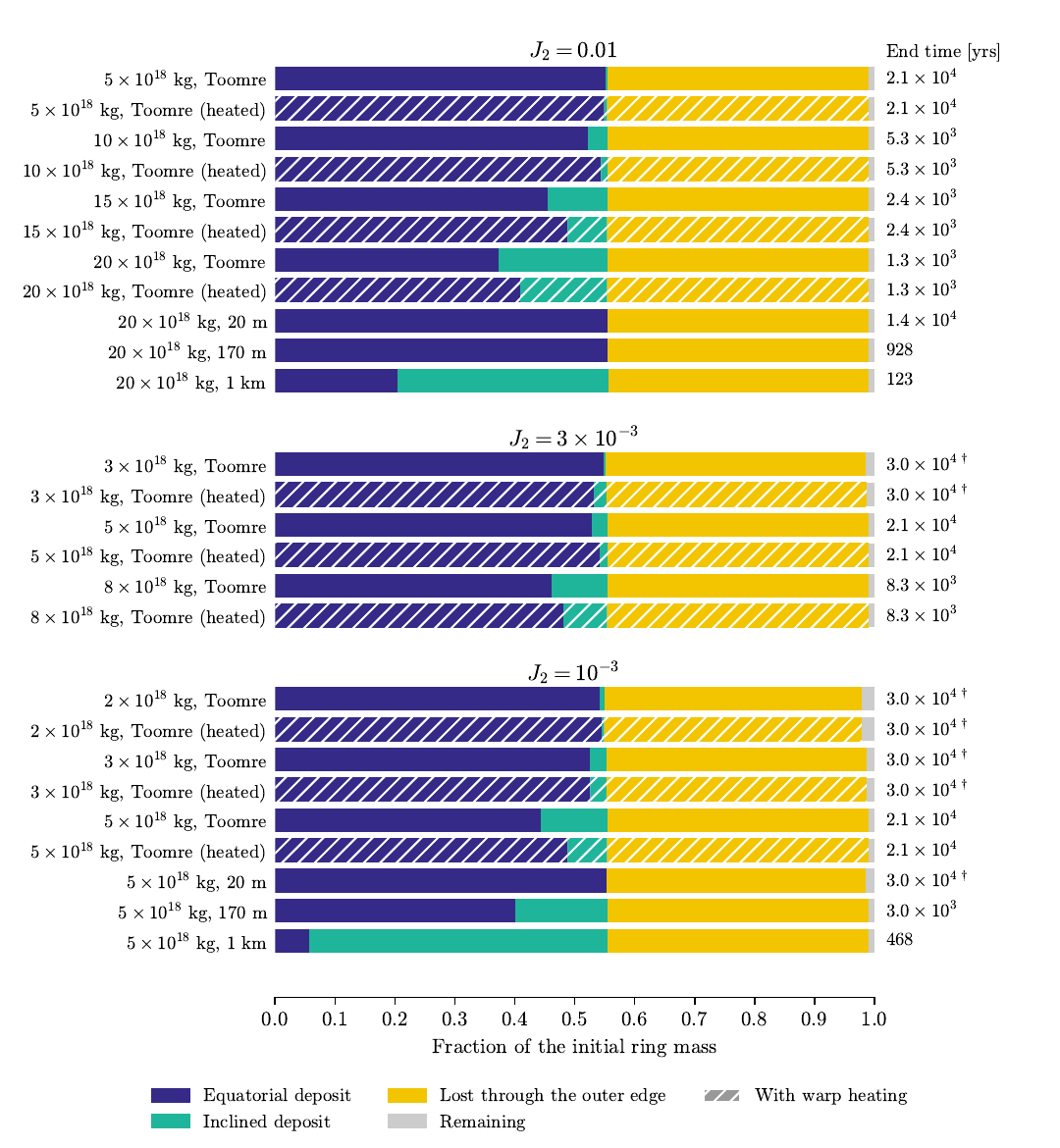}
\caption{Fate of the whole ring for the narrow impact annulus ($1.5$--$1.87\,\RI$, $i_0=20^\circ$), one bar per run. Each bar divides the initial ring mass into the fraction deposited on the body with a tilt below $1^\circ$ (equatorial), the fraction deposited with a tilt above $1^\circ$ (inclined), the fraction lost through the outer edge, and the fraction remaining in the disk when the run stopped. The time at which each run stopped is given on the right. Runs stop at $1\%$ remaining or at $3\times10^4$ yrs, and the runs that reached the time limit are marked with $^\dagger$. Hatched bars are runs with warp heating. Toomre is the baseline size rule, and the rows labeled $20$ m, $170$ m, and $1$ km are unheated runs with a fixed particle size. Unheated and heated Toomre runs differ in the tilt-step scheme and tolerances, and the heated runs at $J_2=10^{-3}$ use looser step limits than the other heated runs (Sec.~\ref{sec:stepping}).}\label{fig:sweepbars}
\end{figure*}

We followed the whole life of the narrow ring over a grid of ring masses at $J_2=0.01$, $3\times10^{-3}$, and $10^{-3}$, with and without warp heating (Figs.~\ref{fig:sweep} and~\ref{fig:sweepbars}). In every run that drained, $43.6\%$ of the ring leaves through the outer edge, as the analytic estimate of Eq.~(\ref{eq:pabs}) predicts, independent of ring mass and $J_2$; the ring mass only changes how the inward $56\%$ divides between the inclined and equatorial deposits. At $J_2=0.01$ the inclined deposit grows from $0.2\%$ of the ring at $5\times10^{18}$ kg to $18\%$ at $2\times10^{19}$ kg, and a lower $J_2$ moves the rise to lower mass. The size rules of Sec.~\ref{sec:closures} change the split at fixed mass: the inclined deposit rises from zero at $20$ m to $0.35$--$0.50$ at $1$ km, with the Toomre rule at $0.11$--$0.18$. The heated runs follow the unheated ones to within $0.05$ of the ring mass. The thresholds above describe the earliest, most inclined debris: at the narrow-annulus threshold for $J_2=0.01$ only $\sim2\%$ of the delivered mass is inclined, and a third of it is inclined only at $2\times10^{19}$ kg. Whether so small an inclined component could be resolved in the topography will require future observation and characterization.

\subsection{Ridge Mass and Impactor Size}\label{sec:chain}
We take $M_{\mathrm{ridge}}\sim10^{18}$ kg. The ring that delivers it has $M_{\mathrm{disk}}=M_{\mathrm{ridge}}/f_{\mathrm{in}}\gtrsim1.8\times10^{18}$ kg. Inverting Eq.~(\ref{eq:Msurv}) gives the impactor diameters of Table~\ref{tab:chain}: at $U=v_{\mathrm{esc}}$ at least $420$ km, a large fraction of the diameter of Iapetus ($1470$ km), and at $5$ km/s $116$--$315$ km. Since $D\propto\Md^{1/3}$, the whole ridge-ring range $(0.5$--$7)\times10^{18}$ kg needs impactor diameters of $76$--$498$ km at $5$ km/s. The uncertainty in $\varepsilon$ alone is a factor of $2.7$ in diameter.

\begin{table}[!t]
\centering
\caption{Impactor diameter needed to put $M_{\mathrm{disk}}=1.8\times10^{18}$ kg into the bound window for $f_{\mathrm{up}}=1$ ($0.5$ in brackets): the energy bound of Eq.~(\ref{eq:Msurv}) with $\eta=0.1$ at $U=v_{\mathrm{esc}}$, and the \citet{HH11} power law at $U=5$ km/s.\label{tab:chain}}
\begin{tabular}{@{}cccc@{}}
\toprule
$\varepsilon$ & $w$ & $D$ [km], $U=v_{\mathrm{esc}}$ & $D$ [km], $U=5$ km/s\\
\midrule
0.90 & 0.138 & 420 (530) & 116 (146)\\
0.95 & 0.058 & 580 (730) & 160 (201)\\
0.98 & 0.008 & 1130 (1430) & 315 (397)\\
\bottomrule
\end{tabular}
\end{table}

\begin{figure}[!t]
\centering
\includegraphics[width=0.62\columnwidth]{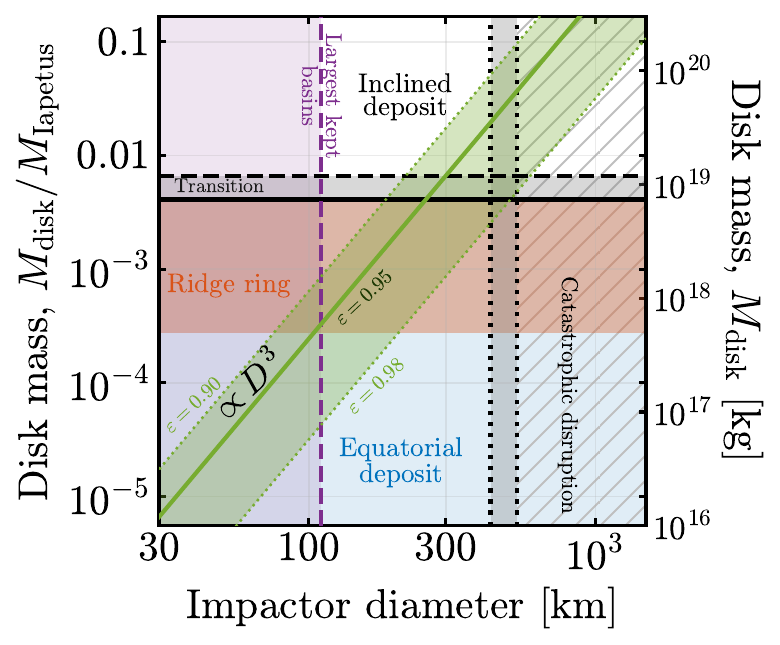}
\caption{Ring mass supplied by one impact at $5$ km/s as a function of impactor diameter (rock, $2700$ kg/m$^3$, $f_{\mathrm{up}}=1$). The green band spans $\varepsilon=0.98$ to $0.90$, with $\varepsilon=0.95$ as the line. Orange: Ring mass needed for the ridge. Gray band: The equatorial--inclined transition of the narrow impact annulus at $J_2=0.01$ from the full solver (first $3\%$ and $10\%$ delivered, Table~\ref{tab:narrow}), with equatorial deposits below it (blue). Purple band: Impactor sizes of the largest basins that Iapetus has kept ($30$--$110$ km for $3$--$5$ km/s). Gray vertical band: The catastrophic-disruption threshold of Iapetus for $c^\star=1.9$ to $5$, and hatching beyond it.}\label{fig:impact}
\end{figure}

Two limits bound the impactor. The catastrophic-disruption threshold of Iapetus \citep{LS12}, for $c^\star=1.9$ to $5$, is an impactor of $430$ to $530$ km at $5$ km/s, so the largest ring mass one impact can supply is $(5$--$9)\times10^{18}$, $(3.5$--$6.6)\times10^{19}$ and $(0.9$--$1.7)\times10^{20}$ kg for $\varepsilon=0.98$, $0.95$, and $0.90$ (Fig.~\ref{fig:impact}). The equatorial threshold of the impact ring ($7.4\times10^{18}$ kg at $J_2=0.01$) is reached by impactors of $190$, $260$, and $500$ km diameter at $5$ km/s for $\varepsilon=0.90$, $0.95$, and $0.98$. The impactor size is therefore limited by the crater record: the disruption limit lies above the equatorial threshold for $\varepsilon=0.90$ and $0.95$, and only within the disruption band for $\varepsilon=0.98$. The largest basins that Iapetus has kept are seven large complex basins of $340$--$800$ km \citep{Giese08}, which are not erased by viscous relaxation, so the basin of a ring-forming impactor would be visible unless later impacts destroyed it. With the transient-crater fit of \citet{Collins05} and the observed simple-to-complex transition of $11$ km \citep{Giese08}, final diameters of $340$--$800$ km correspond to impactors of $\sim30$--$85$ km at $5$ km/s ($\sim40$--$110$ km at $3$ km/s); the fit is calibrated to Earth materials, so the diameters are uncertain by a factor of $0.7$--$1.6$. The largest such impactor supplies $7\times10^{17}$, $3\times10^{17}$, and $4\times10^{16}$ kg of bound debris for $\varepsilon=0.90$, $0.95$, and $0.98$. This reaches the lower end of the ridge-ring range only for $\varepsilon=0.90$, and is a factor of $\sim10$ below the equatorial threshold of the impact ring.

The impactor sizes assume that collisions circularize the bound ejecta before it returns to the surface. Incomplete circularization and $f_{\mathrm{up}}<1$ only raise the required impactor, so the sizes are conservative bounds.

\section{Discussion}\label{sec:discussion}

\subsection{Implications for the Equatorial Ridge of Iapetus}\label{sec:ridge}
The inclination of the delivered debris is set by the ring mass: a ring lighter than $M_{1/2}$ loses its tilt before it reaches the body and deposits equatorially, and a heavier ring delivers debris that is still inclined. The ridge, $(0.3$--$4)\times10^{18}$ kg, needs a ring of $M_{\mathrm{disk}}=M_{\mathrm{ridge}}/f_{\mathrm{in}}$. For the baseline annulus ($f_{\mathrm{in}}=0.283$) this is $(1$--$14)\times10^{18}$ kg, a factor of $2$--$27$ below the first-$3\%$ threshold at $J_2=0.01$, and exceeds the $J_2=10^{-3}$ threshold ($7.1\times10^{18}$ kg) only for masses above $7\times10^{18}$ kg. For the narrower impact annulus ($f_{\mathrm{in}}=0.56$) the ring is $(0.5$--$7)\times10^{18}$ kg and the thresholds are $7.4\times10^{18}$ and $1.2\times10^{19}$ kg at $J_2=0.01$ (Table~\ref{tab:narrow}), so the ring is equatorial below $\sim5\times10^{18}$ kg at $i_0=20^\circ$ and $\sim4\times10^{18}$ kg at $45^\circ$ (Sec.~\ref{sec:phase}). The model neglects ring self-gravity, which would keep a ring coherent and inclined; for the narrow annulus it is $0.4$ of the $J_2$ precession at $5\times10^{18}$ kg and $J_2=0.01$ and larger at lower $J_2$ (Sec.~\ref{sec:phase}). The equatorial result for an impact ring is therefore indicated for $J_2\sim0.01$ and masses below $\sim4$--$5\times10^{18}$ kg, with no assumption about the initial inclination. It relies on three inputs: $\varrho=\nu_{\mathrm{w}}/\nu_{\mathrm{sh}}$ (the tip tilt changes by a factor of $2$--$3$ over $\varrho=2$--$4$), the boundary condition at the body, and the particle-size rule.

The same map bounds the ring from above: a broad disk heavier than $\sim(0.7$--$2.7)\times10^{19}$ kg ($J_2=10^{-3}$--$0.01$) would have deposited inclined debris, and for an impact annulus the bound is $\sim(2.3$--$7.4)\times10^{18}$ kg. With the ridge mass as the lower bound, an impact ring lies in a window of a factor of $\sim5$--$15$. A larger $\varrho$ damps the tilt faster and raises these bounds (Sec.~\ref{sec:tilt}). Warp heating raises them by up to $\sim50\%$.

The Toomre rule gives $\nu_{\mathrm{sh}}\propto\Sigma^2$, while fixed-size particles give $\nu_{\mathrm{sh}}\propto\Sigma$, and the two move the threshold differently. In full-life runs with fixed sizes of $20$ m, $170$ m, and $1$ km at $J_2=0.01$ and $2\times10^{19}$ kg, only the $1$ km run leaves an inclined deposit, $0.35$ of the ring (Toomre: $0.18$). At $J_2=10^{-3}$ and $5\times10^{18}$ kg the $20$ m run leaves none, and the $170$ m and $1$ km runs leave $0.15$ and $0.50$ of the ring (Toomre: $0.11$). The deposit grows with particle size at fixed mass, as the simplified analytic model of Sec.~\ref{sec:closures} predicts ($M_{\mathrm{crit}}\propto J_2/s$). The critical masses we quote are those of the Toomre rule, our baseline; in the simplified model fixed sizes shift them by a factor of $3$ for $1$ km particles and by factors of $18$ and $150$ for $170$ m and $20$ m (Sec.~\ref{sec:closures}).

\citet{Levison11} proposed that the ridge is the remnant of a ring from an impact-generated satellite that also despun Iapetus. They did not model the ring inclination; the equatorial position follows from a collisionally damped ring settling onto the equator \citep{Ip06}. They estimated a spreading time of $9$--$286$ yrs, a lower limit on the ridge mass of $5.5\times10^{17}$ kg, and a satellite mass ratio $0.006<q<0.015$. Our model supports their equatorial outcome and sets the ring mass below which it holds. Our arrival time ($116$ yrs estimated at $10^{18}$ kg for the baseline annulus, $8.3$ yrs for the first $1\%$ of the narrow one) is inside their range and varies as $M_{\mathrm{disk}}^{-2}$, and our ring mass is consistent with their lower limit. A ring heavier than $M_{\mathrm{crit}}\simeq(2.5$--$3.7)\times10^{19}$ kg at $J_2=0.01$ (broad ring, as from a disrupted satellite) delivers inclined debris. Their satellite masses, $1.1$--$2.7\times10^{19}$ kg, are comparable to this threshold, so in our model a ring made from the whole satellite would be equatorial only for $J_2\gtrsim2\times10^{-3}$--$0.01$, and otherwise only part of the satellite should become the ring. The despinning and the tidal delivery of the ring are outside our model.

The main constraint on the impactor scenario is the supply of ring material. Of the ejecta above $\varepsilon v_{\mathrm{esc}}$, $86$--$99\%$ escape, independent of the impact speed, so bound masses of $(0.5$--$7)\times10^{18}$ kg need an impactor of $\gtrsim76$ km ($\gtrsim115$ km for a ridge of $10^{18}$ kg), against the $\sim30$--$85$ km that the largest basins imply at $5$ km/s (Sec.~\ref{sec:chain}). A single impact limited by the crater record therefore reaches only the lower end of the ridge mass, and only for $\varepsilon=0.90$, unless its basin has been erased. The ridge is a permanent deposit, so it need not come from one ring. Impacts add their deposits only if the rings stay separate: each ring must drain before the next forms, and each must lie below $M_{\mathrm{crit}}$. A ring has delivered most of its inward share after $\sim10\,t_0$ (Eq.~\ref{eq:drain}), with $t_0\propto M_{\mathrm{d}}^{-2}$, so the required spacing is $\sim10^3$ yrs at $10^{18}$ kg and $\sim10^5$ yrs at $10^{17}$ kg. The basins of Iapetus are separated by far more than this. A swarm of impacts closer in time, as from a disrupted body, would merge into one ring of the summed mass and is subject to $M_{\mathrm{crit}}$ as a single ring is. The seven basins of $340$--$800$ km \citep{Giese08} would supply $\sim(0.06$--$3)\times10^{18}$ kg to the ridge for $\varepsilon=0.90$--$0.95$, enough for the lower part of the range, provided nothing removes the ridge between impacts. The largest basin and the ridge have similar ages, and an impact on the equator would bury earlier ridge material, so the ridge would be a composite of many impactors and epochs. Depending on how the ejecta divides between impactor and Iapetus material, chemical and isotopic comparison of the ridge with the surrounding terrain may help identify its origin. A ring from a tidally disrupted satellite \citep{Levison11,Dombard12} is another source, which the ejecta law does not describe.

\subsection{Other Saturnian Moons}\label{sec:moons}
We ran the solver with the tide of Saturn for each mid-sized moon, with the ring geometry of Iapetus scaled to the moon (inner edge $1.5$ moon radii, outer edge $1.2(9M_{\mathrm{moon}}/\pi\rho)^{1/3}$, $\rho=10^3$ kg/m$^3$) and the measured $J_2$ where there is one (Enceladus, $5.44\times10^{-3}$, \citealt{Iess14}; Dione, $1.50\times10^{-3}$, \citealt{Zannoni20}; Rhea, $9.5\times10^{-4}$, \citealt{Tortora16}) and the hydrostatic value otherwise (Mimas, Tethys; \citealt{MD99}). Table~\ref{tab:moons} gives the ring mass $M_{1/2}$ at which half of the first $3\%$ and $10\%$ of the delivery is inclined by more than $1^\circ$. The values agree with the front-parameter prediction with $\Pi_c=20$ and $9$, read off the Iapetus map without adjustment, to within $5$--$25\%$.

\begin{table*}[!t]
\centering\small
\caption{Ring mass $M_{1/2}$ above which half of the first $3\%$ or $10\%$ of the delivered debris is inclined by more than $1^\circ$, from the solver for the baseline annulus scaled to each moon, with the tide of Saturn, without warp heating, $i_0=20^\circ$, $\rho=10^3$ kg/m$^3$. The value for Enceladus at $10\%$ is a lower bound from the largest ring run.}\label{tab:moons}
\begin{tabular}{lccccc}
\toprule
Moon & $J_2$ & $M_{\mathrm{moon}}$ [kg] & $M_{1/2}$ [kg], $3\%$ & $M_{1/2}/M_{\mathrm{moon}}$ & $M_{1/2}$ [kg], $10\%$\\
\midrule
Mimas & $2.2\times10^{-2}$ & $3.8\times10^{19}$ & $5.4\times10^{17}$ & $1.4\times10^{-2}$ & $6.6\times10^{17}$\\
Enceladus & $5.4\times10^{-3}$ & $1.1\times10^{20}$ & $8.0\times10^{17}$ & $7.3\times10^{-3}$ & $\gtrsim1.0\times10^{18}$\\
Tethys & $6.6\times10^{-3}$ & $6.2\times10^{20}$ & $3.7\times10^{18}$ & $6.0\times10^{-3}$ & $6.1\times10^{18}$\\
Dione & $1.5\times10^{-3}$ & $1.1\times10^{21}$ & $4.0\times10^{18}$ & $3.6\times10^{-3}$ & $5.5\times10^{18}$\\
Rhea & $9.5\times10^{-4}$ & $2.3\times10^{21}$ & $6.9\times10^{18}$ & $3.0\times10^{-3}$ & $8.9\times10^{18}$\\
Iapetus & $1.0\times10^{-2}$ & $1.8\times10^{21}$ & $2.9\times10^{19}$ & $1.6\times10^{-2}$ & $3.4\times10^{19}$\\
\bottomrule
\end{tabular}
\end{table*}

The critical mass of Iapetus is a factor of $4$--$8$ above that of Rhea, Dione, and Tethys and $\sim35$--$55$ times that of Mimas and Enceladus. The mass of an impact ring at any other moon is unknown, and the $J_2$ of Mimas, Tethys, and Iapetus are unmeasured. \citet{Schenk11} map a great circle of bluish patches on Rhea, inclined $1.8^\circ$ to the equator and no more than 10 km wide, with no equatorial ridge, and interpret it as ring material that reached the surface. Cassini imaging finds no material orbiting Rhea now \citep{Tiscareno10}, so the band would record a ring that has since gone. The $1.8^\circ$ is measured against the current best mapping coordinates, and \citet{Schenk11} note that an inclination of this size is not expected, so it may reflect the coordinate system and not an offset of the deposit. An equatorial band requires a ring lighter than $6.9\times10^{18}$ kg ($0.3\%$ of the mass of Rhea) for the baseline annulus, and $\sim2\times10^{18}$ kg ($0.1\%$) for the narrower annulus of an impact. An inclined deposit cannot form a single narrow great circle: at the surface of Rhea the nodes precess once in $\sim90$ d from $J_2$ alone, and delivery takes years, so inclined debris arrives at all node longitudes and spreads over a band of latitudes. The narrow band is therefore the equatorial deposit of a ring below the threshold.

In general, ring formation is easy: ejecta between the escape speed and the speed that carries them out of the Hill sphere stay bound (Sec.~\ref{sec:ic}), and the ring delivers a large part of its mass to the body within $100$--$10^4$ yrs (Fig.~\ref{fig:sweepbars}). The ring needs only $0.03$--$0.4\%$ of the mass of the moon, so impact rings should form wherever a large impact ejects bound debris, and moons differ in what the ring leaves behind. A ring lighter than $M_{1/2}$ deposits equatorially in a narrow strip that can stand as a ridge, and a heavier one spreads inclined debris over a band that builds no ridge. Saturn contributes in two ways. Iapetus orbits at $59$ Saturn radii, so its Hill radius is $49$ moon radii, against $7.6$ for Rhea, $5.8$ for Dione, $4.0$ for Tethys, $3.8$ for Enceladus, and $2.6$ for Mimas; at Iapetus the ring can spread over many radii, whereas at the inner moons Saturn truncates it close to the surface (for Mimas the Hill radius is below the outer edge we used, so its row is illustrative). And the tide of Saturn adds to the nodal precession, equaling the $J_2$ term at $1.1$--$1.2$ moon radii for the inner moons but changing the Iapetus thresholds by $\lesssim10\%$. With the largest $J_2$ and mass, Iapetus has the largest critical mass in absolute terms, so a ring of a given mass is more likely to be equatorial at Iapetus and inclined at the others. This is consistent with the Rhea band and with the absence of ridges elsewhere, but the argument is limited: the $J_2$ of several moons is inferred, the ring masses are unknown, and a ridge could be erased by later geology at a more active moon.

\subsection{Phase Diagram of Outcomes}\label{sec:phase}
\begin{figure}[!t]
\centering
\includegraphics[width=0.62\columnwidth]{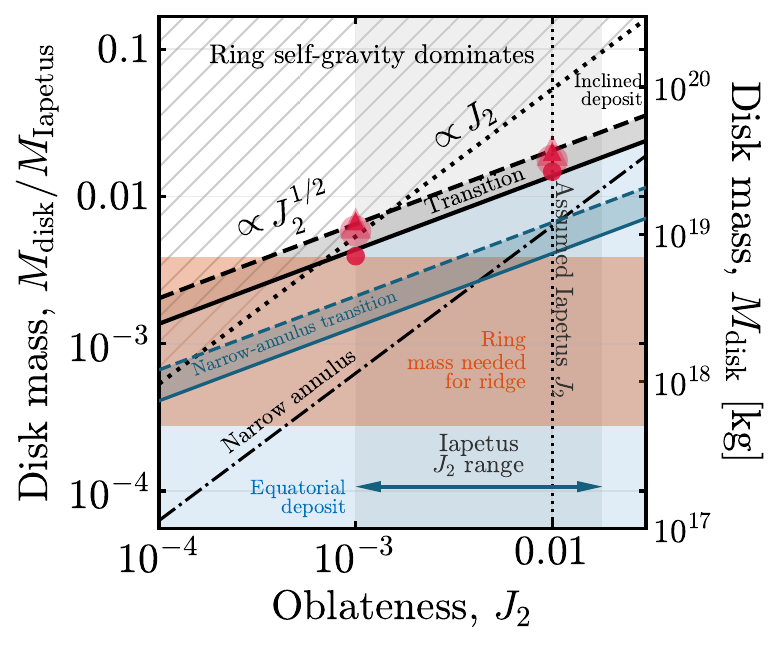}
\caption{Outcome of ring delivery at Iapetus in the plane of $J_2$ and ring mass, for the baseline annulus ($1.5$--$2.82\,\RI$). Solid and dashed lines: Critical mass for the first $3\%$ ($\Pi_c=20$) and $10\%$ ($\Pi_c=9$) of the delivery, $\propto J_2^{1/2}$ (Eq.~\ref{eq:Mcrit}); the gray band between them is the transition. Markers are the full-solver thresholds of Sec.~\ref{sec:map} for the first $3\%$ (circles) and $10\%$ (triangles), without (dark red) and with (light red) warp heating. Dotted line: Ring mass at which ring self-gravity equals the precession from $J_2$, $\propto J_2$ (Eq.~\ref{eq:Msg}); hatching marks where the model does not apply. Dash-dot line: the same limit for the narrow impact annulus ($1.5$--$1.87\,\RI$; $\simeq0.6\,J_2M_{\mathrm{Iapetus}}$). Teal band: the transition for the narrow impact annulus, between the first $3\%$ (solid) and $10\%$ (dashed) of the delivery ($7.4\times10^{18}$ and $1.2\times10^{19}$ kg at $J_2=0.01$, Table~\ref{tab:narrow}, scaled as $J_2^{1/2}$); the black lines and markers are for the baseline annulus. Orange: Ring mass needed for the ridge. The arrow spans the range of $J_2$ over which we vary it, and the vertical dotted line is the assumed value.}\label{fig:phase}
\end{figure}

Two boundaries in the plane of $J_2$ and ring mass summarize the results (Fig.~\ref{fig:phase}). The first follows from the precession gradient $\omega_p'\propto J_2$ and, for a fixed annulus with the Toomre rule, $\nu_{\mathrm{sh},0}\propto M_{\mathrm{disk}}^2$, so $\Pi_{\mathrm{front}}\propto J_2M_{\mathrm{disk}}^{-2}$. Setting $\Pi_{\mathrm{front}}=\Pi_c$ gives
\begin{equation}\label{eq:Mcrit}
M_{\mathrm{crit}}(J_2)=M_{\mathrm{crit}}(J_2^{\mathrm{ref}})\left(\frac{J_2}{J_2^{\mathrm{ref}}}\right)^{1/2},
\end{equation}
with $M_{\mathrm{crit}}=2.5\times10^{19}$ kg ($\Pi_c=20$) and $3.7\times10^{19}$ kg ($\Pi_c=9$) at $J_2^{\mathrm{ref}}=0.01$. The two values bound the first $3\%$ and $10\%$ of the delivery and give the band in Fig.~\ref{fig:phase}. Below the band the debris is equatorial and above it inclined.

The second boundary is set by self-gravity. The tilt equation treats the ring as test particles precessing in the field of the body. This fails when the ring's own gravity is a significant part of the precession, because a self-gravitating disk carries a warp as a bending wave and tends to precess coherently \citep{BT08}. The precession from the ring is $\omega_{\mathrm{SG}}\sim G\Sigma/(\Omega r)$, and equating it to $\omega_{J_2}=\tfrac32J_2\Omega(\RI/r)^2$ at $r=1.5\,\RI$ for the baseline annulus gives
\begin{equation}\label{eq:Msg}
\frac{M_{\mathrm{SG}}}{M_{\mathrm{moon}}}\simeq5\,J_2 ,
\end{equation}
which is $9\times10^{19}$ kg for Iapetus at $J_2=0.01$. The narrow impact annulus is $4.6$ times denser, and $M_{\mathrm{SG}}\simeq0.6\,J_2M_{\mathrm{moon}}$ ($1.1\times10^{19}$ kg at $J_2=0.01$ and $1.1\times10^{18}$ kg at $10^{-3}$). At its thresholds the ring precession is $0.65$ of the $J_2$ precession at $J_2=0.01$ and $2.0$ times it at $10^{-3}$. A ring heavier than $M_{\mathrm{SG}}$ is outside the model; a coherent warp should deposit inclined debris. Since $M_{\mathrm{crit}}\propto J_2^{1/2}$ and $M_{\mathrm{SG}}\propto J_2$, the lines cross at $J_2\simeq(0.7$--$1.8)\times10^{-3}$ for the baseline annulus and at $\simeq4\times10^{-3}$ for the narrow one, below which the winding picture does not apply at any ring mass. The shaded $J_2$ range in the figure is that over which we vary it ($10^{-3}$ to $1.8\times10^{-2}$, the upper end being the homogeneous-ellipsoid limit), the dotted vertical line is the baseline, and the orange band is the ring mass needed for the ridge.

The linear tilt equation omits the warp-driven radial inflow \citep{Pringle92} and the aspect ratio of the layer, which reaches $H/r\sim0.25$ in the hottest edge cells. The two populations are treated with $\beta=0$ (Sec.~\ref{sec:partition}), and the dispersions are set by the balance of heating and cooling. The particle size, $\varrho$, and $J_2$ are the largest uncertainties, and ring self-gravity limits the range of validity (Sec.~\ref{sec:phase}).

The tilt equation is also linear in the tilt, with the nodal precession rate evaluated at $\cos i_0$, so the results are limited to moderate initial tilts. Since $\omega_p\propto\cos i_0$, the scalings give $M_{\mathrm{crit}}\propto\cos^{1/2}i_0\,[\ln(1.48\,i_0/i_{\mathrm{th}})]^{-3/4}$, which lowers the narrow-annulus threshold of $7.4\times10^{18}$ kg at $i_0=20^\circ$ to $\sim5.5\times10^{18}$ kg at $45^\circ$ and to $\sim2.5\times10^{18}$ kg at $80^\circ$. The ring masses that deposit equatorially in the narrow annulus at $J_2=0.01$ scale in the same way, from $\sim5\times10^{18}$ kg at $20^\circ$ to $\sim4\times10^{18}$ kg at $45^\circ$ and $\sim2\times10^{18}$ kg at $80^\circ$. The small-angle replacement of $\sin i$ by $i$ is accurate to $\sim10\%$ at $45^\circ$, so we restrict the equatorial result to $i_0\lesssim45^\circ$. Solver runs up to $i_0=80^\circ$ follow the same trend: for $5\times10^{18}$ kg in the narrow annulus at $J_2=0.01$, the fraction of the first $3\%$ of the ring to arrive that is inclined by more than $1^\circ$ rises from $0.06$ to $0.34$ and $1.0$ at $i_0=20^\circ$, $45^\circ$, and $80^\circ$, as the scaling predicts.

\begin{figure}[!t]
\centering
\includegraphics[width=0.6\columnwidth]{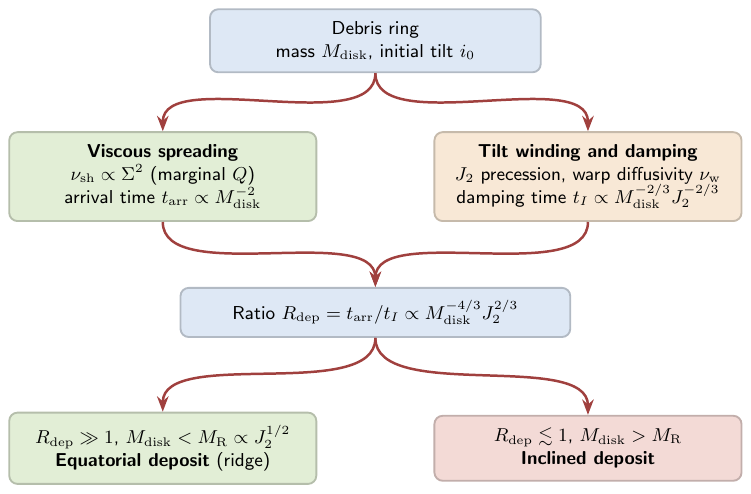}
\caption{How the outcome is decided. A debris ring of mass $\Md$ and initial tilt $i_0$ evolves in two competing ways. It spreads viscously, with $\nu_{\mathrm{sh}}\propto\Sigma^2$ from the marginal-$Q$ size rule (Eqs.~\ref{eq:sQ} and~\ref{eq:spread}), which delivers the first debris after $\tarr\propto\Md^{-2}$ (Eq.~\ref{eq:tarr}). Its tilt winds and damps (Eq.~\ref{eq:tilt}), which brings the tilt of the arriving debris below the threshold after $\tI\propto\Md^{-2/3}J_2^{-2/3}$ (Eq.~\ref{eq:tI}). Their ratio $\Rc=\tarr/\tI\propto\Md^{-4/3}J_2^{2/3}$ (Eq.~\ref{eq:R}) sets the deposit. If $\Rc\gg1$, which holds for $\Md<M_{\mathrm{R}}\propto J_2^{1/2}$ (Eq.~\ref{eq:Mc}), the deposit is equatorial and can form the ridge. If $\Rc\lesssim1$, it is inclined.}\label{fig:flow}
\end{figure}

Figure~\ref{fig:flow} summarizes the physical drivers of the outcome. A ring of mass $\Md$ and initial tilt $i_0$ evolves in two ways at once. It spreads viscously, which delivers the first debris to the body after $\tarr\propto\Md^{-2}$, and its tilt winds and damps, which brings the tilt of the arriving debris below $i_{\mathrm{th}}$ after $\tI\propto\Md^{-2/3}J_2^{-2/3}$. The ratio $\Rc=\tarr/\tI\propto\Md^{-4/3}J_2^{2/3}$ decides the deposit. A ring lighter than $M_{\mathrm{R}}\propto J_2^{1/2}$ (Eq.~\ref{eq:Mc}) arrives after its tilt has damped and deposits on the equator, as the ridge requires, and a heavier ring delivers inclined debris. The full solver finds the same transition at $M_{\mathrm{crit}}=(2.5$--$3.7)\times10^{19}$ kg at $J_2=0.01$ (Eq.~\ref{eq:Mcrit}), with the same $J_2^{1/2}$ scaling.

\section{Conclusions}\label{sec:conclusions}
We have built a model of a debris ring that spreads viscously while the oblateness of the central body winds and damps its tilt, and applied it to the equatorial ridge of Iapetus. The outcome is set by the ratio $\Rc$ of the arrival time of the debris to the tilt-damping time. Because the viscosity scales as $\Sigma^2$ when the particle size is set by marginal gravitational stability, $\Rc$ rises steeply as the ring mass falls. The first debris to reach the body comes from the spreading front, which carries its tilt with it, so the delivered tilt is far larger than the winding law for a uniform ring gives, and a single front parameter $\Pi_{\mathrm{front}}\propto J_2\Sigma^{-2}$ organizes it. The deposit switches from equatorial to inclined over a factor of $3$--$5$ in ring mass, at a critical mass $M_{\mathrm{crit}}\propto J_2^{1/2}$ that is about three times lower for the narrow impact annulus than for a broad ring. Warp heating moves it by at most $\sim50\%$, and the particle-size rule moves the simplified-model value by a factor of $3$ for $1$ km particles and by two orders of magnitude for $20$ m particles.

A broad ring of the mass the ridge needs, $(1$--$14)\times10^{18}$ kg, deposits equatorially at $J_2=0.01$ for initial tilts up to $\sim45^\circ$, and the model applies for $J_2\gtrsim(0.7$--$1.8)\times10^{-3}$, above the self-gravity crossing of the baseline annulus. For an impact ring of $(0.5$--$7)\times10^{18}$ kg the equatorial result holds for $J_2\gtrsim4\times10^{-3}$ and masses below $\sim5\times10^{18}$ kg at $i_0=20^\circ$ and $\sim4\times10^{18}$ kg at $45^\circ$. An equatorial ridge is therefore what a ring of the required mass produces, and rings several times heavier than the threshold would have laid down inclined debris. The difficulty lies in the supply of the ring. Of the ejecta that could remain bound, $86$--$99\%$ escape, so a ring of the ridge mass needs an impactor of $\gtrsim76$ km, against the $\sim30$--$85$ km that the largest basins imply at $5$ km/s. A single impact limited by the crater record retains enough mass to reach only the lower end of the ridge range, and only for $\varepsilon=0.90$. The mass retained is the main obstacle to an impact origin, which points instead to a ring supplied by infall, such as the debris of a tidally disrupted satellite, or to the sum of many smaller impact rings, which add only if they are separated by more than the time each ring takes to drain. Chemical and isotopic comparison of the ridge with other terrain may help identify its origin.

The model also maps where rings of this kind can leave a mark on other bodies. A ring leaves a deposit that can be observed only if it is massive enough to build a feature, light enough to arrive equatorial or to be recognized as inclined, and delivered to a moon large enough for the deposit to be measured. The critical mass sets the upper limit and grows with $J_2$ and with the size of the moon. The extent of the region over which the ring can spread depends on the accretion zone that the host planet leaves to the moon, which at Iapetus, with a Hill radius of $49$ moon radii, is far larger than at the inner moons of Saturn, where the planet truncates the ring close to the surface. Iapetus combines the largest critical mass of the Saturnian moons examined with the largest zone, which allows it to hold a ring heavy enough to build a ridge and still deposit it on the equator. Rhea has the lowest $J_2$ of the moons examined. Its ring would deposit equatorially only up to $\sim0.3\%$ of the mass of the moon for the baseline annulus ($\sim0.1\%$ for an impact annulus), and the narrow bluish band there is consistent with an equatorial deposit from a ring lighter than this, the $1.8^\circ$ tilt of the band potentially being a property of the mapping.

A new element of our model is the viscous front and the tilt it carries to the body. Near the end of the front, the particles are nearly collisionless, and a small collisional $N$-body simulation of a narrow ring could probe the front evolution and the tilt at the tip directly, testing the continuum treatment there.

\begin{acknowledgments}
The author wishes to thank Benjamin Weiss for suggesting the problem of Iapetus's ridge formation during the Fall of 2013, motivating development of this paper over the past several years. 

During the completion of this manuscript, the author used Claude to verify the literature, and to verify the variable inventory and construct Table~\ref{tab:notation}. AI was not used otherwise in the writing of this paper.
\end{acknowledgments}

\bibliographystyle{aasjournalv7}
\bibliography{refs}

\end{document}